\documentclass[10pt]{article}
\usepackage[T1]{fontenc}
\usepackage[utf8]{inputenc}
\usepackage{arxiv}
\usepackage{amsmath,amssymb,bm}
\usepackage{graphicx,booktabs,array}
\usepackage{microtype,placeins,needspace}
\usepackage{algorithm,algpseudocode}
\graphicspath{{figures/}}
\usepackage[font=small,labelfont=bf,skip=5pt]{caption}
\usepackage[round,authoryear]{natbib}
\usepackage{xcolor}
\usepackage{url}
\usepackage{hyperref}
\definecolor{linkblue}{HTML}{134D76}
\hypersetup{colorlinks=true,allcolors=linkblue,
  pdftitle={A meshfree streamfunction formulation with independent flux modes for incompressible flows in multiply connected and moving domains},
  pdfauthor={Xin Bian, Xingli Liu, Jianfeng Wu, Qi Gao},
  pdfsubject={Preprint},
  pdfkeywords={Meshfree methods, Reproducing kernels, Streamfunctions, Incompressible flow, Multiply connected domains, Moving boundaries}}
\renewcommand{\shorttitle}{\small\textsc{A meshfree streamfunction formulation with independent flux modes}}
\renewcommand{\headeright}{Preprint}
\renewcommand{\undertitle}{Preprint}
\date{}
\newcommand{\plotspan}{0.95\textwidth}
\newcommand{\dd}{\mathrm{d}}
\newcommand{\TT}{\mathrm{T}}
\newcommand{\ReNum}{\mathit{Re}}
\newcommand{\StNum}{\mathit{St}}
\newcommand{\KCNum}{\mathit{KC}}
\newcommand{\gradperp}{\nabla^{\perp}}
\newcommand{\uhom}{\widetilde{\bm u}_h}
\newcommand{\psihom}{\widetilde{\psi}_h}
\newcommand{\urel}{\bm u_{\rm rel}}

\title{A meshfree streamfunction formulation with independent flux modes for incompressible flows in multiply connected and moving domains}
\author{%
  Xin Bian$^{1,2}$\qquad Xingli Liu$^{2}$\qquad Jianfeng Wu$^{2}$\qquad Qi Gao$^{2,3,*}$\\[7pt]
  \parbox{0.96\textwidth}{\centering\normalfont\small
    $^{1}$State Key Laboratory of Fluid Power and Mechatronic Systems, Zhejiang University, Hangzhou 310027, China\\[2pt]
    $^{2}$School of Aeronautics and Astronautics, Zhejiang University, Hangzhou 310027, China\\[2pt]
    $^{3}$State Key Laboratory of Transvascular Implantation Devices, Transvascular Implantation Devices Research Institute, Hangzhou 310009, China\\[2pt]
    $^{*}$Corresponding author: \href{mailto:qigao@zju.edu.cn}{qigao@zju.edu.cn}}}

\begin{document}
\raggedbottom
\maketitle

\begin{abstract}
We develop a meshfree streamfunction formulation for two-dimensional incompressible flows in multiply connected domains with moving boundaries. Rotated gradients of compactly supported reproducing streamfunctions give a pointwise divergence-free velocity. A squared wall-distance factor and an analytic extension of the prescribed boundary velocity enforce no slip exactly. Since every local streamfunction then vanishes on every wall, the boundary extension alone would determine the net flow through each gap. We restore the independent flux degrees of freedom with one smooth ring function per obstacle. The velocity associated with each ring vanishes on all solid boundaries and carries unit flux across a cut from the outer wall to the corresponding obstacle. We advance the local and ring coefficients together by exponential integration of Stokes diffusion without pressure projection. A manufactured solution yields approximately third-order convergence in velocity with spatial refinement and second-order convergence in time. For twin cylinders, widening the rings until their supports overlap reduces the velocity error from about \(26\%\) to below \(1\%\) and the gap-flux errors to below \(0.3\%\) on the same centres. By moving nearby centres with an oscillating cylinder, we reproduce measured velocity profiles without remeshing. Each ring coefficient gives a cut flux relative to the boundary extension, allowing us to monitor or prescribe that flux without an additional integral constraint. For a confined cylinder at \(\ReNum=100\), fixing the lower-gap flux at its natural mean reduces the peak-to-peak lift coefficient by \(53\%\) while vortex shedding persists. Two-dimensional calculations at \(\ReNum=1000\) show the same qualitative response.
\end{abstract}


\section{Introduction}

Simulating incompressible flow past moving bodies involves three related choices. The first is spatial discretisation. Structured grids offer regular stencils \citep{ghia1982high} and use fast solvers \citep{bai2026jcp}, while unstructured meshes can follow curved walls and resolve narrow gaps \citep{girault1986finite}. Meshfree methods dispense with element connectivity \citep{liu1995reproducing,Ellero2007sph,Hu2007sph}, but accurate differentiation requires a suitable distribution of neighbouring points. The second choice is how to enforce incompressibility. Mixed velocity--pressure methods couple momentum and continuity through a discrete divergence constraint \citep{john2017divergence}. Classical projection methods decouple them by solving a Poisson equation for a pressure correction \citep{chorin1968numerical,guermond2006overview}. This global solve persists in some schemes using scattered nodes \citep{chu2023staggered} or exponential time integration \citep{kooij2018exponential}. For unsteady Stokes flow, \citet{fuselier2016leray} instead constructed a Leray projection from divergence-free and curl-free radial basis functions. Artificial compressibility methods \citep{singh2023entropically} and weakly compressible smoothed particle hydrodynamics \citep{cai2023arbitrary} avoid the pressure Poisson solve but introduce pressure waves that propagate at an artificial sound speed. The third choice is how to represent moving boundaries. Body-fitted arbitrary Lagrangian--Eulerian meshes follow the boundary but may require remeshing after large displacements \citep{donea2004arbitrary}. Immersed boundary methods retain a fixed grid \citep{mittal2005immersed,uhlmann2005immersed}, with the interface treatment affecting leakage \citep{bao2017immersed} and force oscillations \citep{seo2011sharp}. Cartesian cut-cell methods resolve the boundary within intersected cells \citep{chung2006cartesian} and require special care as small fluid cells appear or disappear \citep{schneiders2013accurate}.

Incompressibility can also be built into the velocity space using divergence-free kernels \citep{wendland2009divergence} or, in two dimensions, rotated gradients of scalar streamfunctions. Prescribing the wall velocity fixes both the tangential and normal derivatives of the streamfunction. \citet{tsukanov2003meshfree} used distance functions \citep{rvachev1995rfunctions} to impose boundary conditions directly in a meshfree streamfunction approximation. For steady Stokes flow, \citet{lin2026curl} imposed no slip through algebraic constraints on reproducing kernel coefficients. In a multiply connected domain, these local conditions leave a global degree of freedom for each obstacle. Consider a stationary cylinder in a channel. The inflow fixes the sum of the two gap flow rates. Each rate equals the difference in streamfunction across the corresponding gap, up to orientation. Impermeability makes the streamfunction constant along the cylinder but leaves its value relative to the channel walls undetermined. In their vorticity--streamfunction formulation, \citet{tezduyar1988petrov} used ring functions to test the integral conditions on internal boundaries. A finite element treatment of the unknown constants was developed by \citet{vangijzen1998finite}. In a high-order finite difference scheme, \citet{liu2004high} determined these constants iteratively from integral conditions expressing the single-valuedness of pressure. In a meshfree trial space, a squared wall-distance factor enforces homogeneous no slip but also sets every local streamfunction to zero on every wall. The boundary extension then fixes the flow partition regardless of how finely the gap is resolved.

Here we augment the local reproducing streamfunctions with one smooth ring per obstacle in a meshfree Galerkin formulation of the unsteady Navier--Stokes equations. On the prescribed-velocity boundaries each ring has zero gradient and takes the value one on its own obstacle and zero elsewhere. Its coefficient measures a flux relative to the boundary extension and evolves under the same momentum balance as the local coefficients. A rank argument establishes the minimum number of rings. By varying their widths on a fixed cloud around two cylinders, we show why restoring the independent fluxes alone does not guarantee accurate gap flows. For moving bodies we translate nearby centres with the wall and include the resulting basis motion in the momentum balance. We integrate Stokes diffusion exponentially \citep{cox2002exponential,hochbruck2010exponential} within the divergence-free space, avoiding pressure projection. Finally, we return to the confined cylinder during periodic vortex shedding \citep{williamson1996vortex}. Synthetic-jet experiments on circular \citep{ma2015fourier} and square \citep{qu2017wake} cylinders have examined how the wake responds to periodic forcing. Here we use the ring coefficient to control the flow through the lower gap. At $\ReNum=100$ and $1000$ we compare the free wake with the wake obtained by fixing the lower-gap flux at its natural mean, keeping the total inflow unchanged.

\section{A meshfree streamfunction formulation with independent flux modes}
\label{sec:method}

We first relate the flux across a cut to the difference in streamfunction between its endpoints (Section~\ref{subsec:space}). This relation guides the construction of a meshfree space that combines local reproducing functions with one flux mode per obstacle while preserving the prescribed boundary velocities (Sections~\ref{subsec:rk} and~\ref{subsec:rings}). We then derive the coupled momentum equations for the local and flux coefficients on a moving point cloud and advance them by exponential time integration (Sections~\ref{subsec:ale} and~\ref{subsec:semigroup}). Finally, we show how to evaluate the hydrodynamic force on each obstacle without recovering the pressure field (Section~\ref{subsec:force}).

\subsection{Boundary values and fluxes across cuts}
\label{subsec:space}

Let $\bm x=(x,y)^\TT$ be a point in the fluid domain $\Omega(t)$, with fixed outer contour $\Gamma_0$ and $k$ translating obstacles. Obstacle $m$ has boundary $\Gamma_m(t)$, centre $\bm X_m(t)=(X_m,Y_m)^\TT$ and velocity $\bm U_m(t)=\dot{\bm X}_m=(U_m,V_m)^\TT$. The fluid velocity $\bm u(\bm x,t)=(u,v)^\TT$ and pressure $p$ satisfy the incompressible Navier--Stokes equations at unit density ($\rho=1$),
\begin{equation}\label{eq:ns}
\begin{aligned}
 \partial_t\bm u+(\bm u\cdot\nabla)\bm u
   &=-\nabla p+\nu\nabla^2\bm u+\bm f,\\
 \nabla\cdot\bm u&=0 .
\end{aligned}
\end{equation}
Here $\nu$ is the kinematic viscosity and $\bm f$ the body force per unit mass. We prescribe $\bm u=\bm u_D$ on the solid boundaries and any inlet, collectively denoted by $\Gamma_D$. In particular, no slip gives $\bm u_D=\bm U_m$ on $\Gamma_m$. The channel outlet is treated separately.

To satisfy incompressibility identically, we represent the velocity in terms of a streamfunction $\psi$,
\begin{equation}\label{eq:streamfunction}
 \bm u=(u,v)^\TT=\gradperp\psi
   =(\partial_y\psi,-\partial_x\psi)^\TT .
\end{equation}
The vorticity is then $\omega_z=\partial_x v-\partial_y u=-\nabla^2\psi$.

We incorporate the prescribed velocities through an extension $\psi_{\rm ext}$ chosen so that $\bm u_{\rm ext}=\gradperp\psi_{\rm ext}$ equals $\bm u_D$ on $\Gamma_D$. The discrete fields then admit the decomposition
\begin{equation}\label{eq:decomp}
\begin{aligned}
 \psi_h&=\psi_{\rm ext}+\psihom,\\
 \bm u_h&=\gradperp\psi_h=\bm u_{\rm ext}+\uhom,\\
 \uhom&=\gradperp\psihom,\qquad \uhom|_{\Gamma_D}=\bm0 .
\end{aligned}
\end{equation}
Here the subscript $h$ denotes a spatially discrete approximation, with $h$ representing a characteristic spacing of the point cloud. A tilde denotes the remainder after subtracting the extension.
Note that $\uhom$ is homogemous at $\Gamma_D$.

To determine what $\uhom=\bm0$ implies for $\psihom$, consider a smooth segment of $\Gamma_D$. Let $\bm n=(n_x,n_y)^\TT$ be the unit normal pointing out of the fluid, $\bm t=(-n_y,n_x)^\TT$ the unit tangent and $s$ the arc length increasing in the direction of $\bm t$. Resolving $\uhom=\gradperp\psihom$ along these directions gives
\begin{equation}\label{eq:boundary_components}
\begin{aligned}
 \uhom\cdot\bm n
 &= n_x\partial_y\psihom-n_y\partial_x\psihom
  =\bm t\cdot\nabla\psihom=\partial_s\psihom,\\
 \uhom\cdot\bm t
 &=-n_y\partial_y\psihom-n_x\partial_x\psihom
  =-\bm n\cdot\nabla\psihom=-\partial_n\psihom .
\end{aligned}
\end{equation}
The zero tangential velocity in (\ref{eq:decomp}) requires $\partial_n\psihom=0$. The zero normal velocity gives $\partial_s\psihom=0$, so $\psihom$ is constant along each connected component of $\Gamma_D$. The constants on distinct components need not agree \citep{girault1986finite,liu2004high}.

Differences between these constants measure the flux of $\uhom$ across cuts joining boundary components. To see this, orient a cut $\mathcal C$ from $A$ to $B$ and take $\bm n_{\mathcal C}\,\dd s=(\dd y,-\dd x)^\TT$. Then
\begin{equation}\label{eq:cut}
\begin{aligned}
 \int_{\mathcal C}\uhom\cdot\bm n_{\mathcal C}\,\dd s
 &=\int_{\mathcal C}(\partial_x\psihom\,\dd x+\partial_y\psihom\,\dd y)\\
 &=\psihom(B)-\psihom(A).
\end{aligned}
\end{equation}
Adding a spatially uniform constant to $\psihom$ leaves both $\uhom$ and the flux in (\ref{eq:cut}) unchanged. We therefore set $\psihom=0$ on the connected outer Dirichlet boundary and write $\psihom=c_{\eta,m}$ on $\Gamma_m$. Each $c_{\eta,m}$ then gives the flux of $\uhom$ across any cut $\mathcal C_m$ from the outer Dirichlet boundary to obstacle $m$. A cut from obstacle $m$ to $n$ carries the difference $c_{\eta,n}-c_{\eta,m}$. The total flux $\psi_h(B)-\psi_h(A)$ also includes $\psi_{\rm ext}(B)-\psi_{\rm ext}(A)$, which can depend on the cut endpoints on moving walls.

\subsection{Local reproducing functions and their derivatives}
\label{subsec:rk}

We first construct the local part of the streamfunction approximation. Each of the $N_{\rm cent}$ scattered centres $\bm x_j(t)$ carries a scalar shape function $\widetilde N_j(\bm x,t)$ and an unknown coefficient $c_j(t)$. The velocity in (\ref{eq:decomp}) requires first derivatives of the streamfunction, while the viscous term in the Galerkin formulation involves velocity gradients and hence second derivatives. We construct the shape functions and their derivatives at a fixed time, suppressing $t$ below.

To keep the approximation local, we assign each centre a support radius $\delta_j$ and a compactly supported Wendland $C^4$ weight \citep{wendland1995piecewise},
\begin{equation}\label{eq:wendland_weight}
 W_j(\bm x)=\phi\left(\frac{|\bm x-\bm x_j|}{\delta_j}\right),
 \qquad \phi(r)=\tfrac13(1-r)_+^6(35r^2+18r+3).
\end{equation}
Only centres with $|\bm x-\bm x_j|<\delta_j$ contribute at $\bm x$. Let $h_j$ denote the local spacing and $r_{20,j}$ the distance from $\bm x_j$ to its twentieth nearest neighbour, excluding the centre itself. We use $\delta_j=\max(\beta h_j,\alpha_{\rm inf}r_{20,j})$ on quasi-uniform clouds and $\delta_j=\alpha_{\rm inf}r_{20,j}$ on graded clouds. Unless stated otherwise, $\beta=3.5$ and $\alpha_{\rm inf}=1.35$.

We correct the weights to reproduce every polynomial in $\mathcal P_3$, the space of bivariate polynomials of total degree at most three \citep{liu1995reproducing}. Specifically, we require
\begin{equation}\label{eq:reproduction}
 \sum_j\widetilde N_j(\bm x)q(\bm x_j)=q(\bm x)
 \qquad\text{for all }q\in\mathcal P_3 .
\end{equation}
For a cubic streamfunction, differentiating this identity recovers the corresponding quadratic velocity and linear velocity gradient exactly. At an evaluation point $\bm x_0$, we collect the ten monomials in the scaled local basis
\begin{equation}\label{eq:polynomial_frame}
 \bm p(\bm x)=\left[\left(\frac{\bm x-\bm x_0}{s_0}\right)^{\bm\alpha}\right]_{|\bm\alpha|\leq3},
 \qquad \bm p_j=\bm p(\bm x_j).
\end{equation}
To improve conditioning, we choose $s_0>0$ on the scale of the local support radii. Suitable choices include $\beta h$ for uniform spacing $h$ and the mean support radius of the centres active at $\bm x_0$ for a graded cloud. Writing the reproduction condition as $\sum_j\widetilde N_j\bm p_j=\bm p$ and substituting $\widetilde N_j=W_j\bm p_j^\TT\bm b$ gives the local moment system
\begin{equation}\label{eq:moment_jet}
\begin{aligned}
 \mathcal G(\bm x)&=\sum_j W_j(\bm x)\bm p_j\bm p_j^\TT,\\
 \mathcal G(\bm x)\bm b(\bm x)&=\bm p(\bm x)
      =\sum_j\widetilde N_j(\bm x)\bm p_j .
\end{aligned}
\end{equation}
At each evaluation point, this $10\times10$ system determines the correction vector $\bm b$ from the local geometry, independently of the flow coefficients $c_j$. Since $\bm d^\TT\mathcal G\bm d=\sum_j W_j(\bm d^\TT\bm p_j)^2$ for any vector $\bm d$, $\mathcal G$ is positive definite if and only if no nonzero polynomial in $\mathcal P_3$ vanishes at all centres with positive weight. This requires at least ten active centres, but their number alone cannot guarantee invertibility.

Both $W_j$ and $\bm b$ vary with $\bm x$. To differentiate (\ref{eq:moment_jet}), we hold the local frame $\bm x_0,s_0$ and hence $\bm p_j$ fixed. We set $\bm x=\bm x_0$ only after differentiation so that the derivatives of $\bm p(\bm x)$ are retained. Commas denote spatial derivatives, with indices $1$ and $2$ corresponding to $x$ and $y$. Applying the product rule to $\mathcal G\bm b=\bm p$ gives, for $\mu,\gamma\in\{1,2\}$,
\begin{equation}\label{eq:derivs}
\begin{aligned}
 \mathcal G\bm b_{,\mu}
 &=\bm p_{,\mu}-\mathcal G_{,\mu}\bm b,\\
 \mathcal G\bm b_{,\mu\gamma}
 &=\bm p_{,\mu\gamma}-\mathcal G_{,\mu\gamma}\bm b
       -\mathcal G_{,\mu}\bm b_{,\gamma}
       -\mathcal G_{,\gamma}\bm b_{,\mu}.
\end{aligned}
\end{equation}
All six systems share the same matrix, so one local factorisation suffices for $\bm b$, its two first derivatives and its three distinct second derivatives. Differentiating the corrected weights then gives
\begin{equation}\label{eq:shape_derivatives}
\begin{aligned}
 \widetilde N_{j,\mu}&=\bm p_j^\TT
 (W_{j,\mu}\bm b+W_j\bm b_{,\mu}),\\
 \widetilde N_{j,\mu\gamma}&=\bm p_j^\TT\big(
 W_{j,\mu\gamma}\bm b+W_{j,\mu}\bm b_{,\gamma}
 +W_{j,\gamma}\bm b_{,\mu}+W_j\bm b_{,\mu\gamma}\big).
\end{aligned}
\end{equation}

Polynomial reproduction controls the local approximation properties. Incompressibility follows directly from taking a rotated gradient. For any twice continuously differentiable scalar basis function $N_j$, the velocity basis function $\bm\varphi_j=\gradperp N_j$ satisfies
\begin{equation}\label{eq:solenoidal_basis}
 \nabla\bm\varphi_j=
 \begin{pmatrix}
 N_{j,xy} & N_{j,yy}\\
 -N_{j,xx} & -N_{j,xy}
 \end{pmatrix},
 \qquad
 \nabla\cdot\bm\varphi_j=N_{j,xy}-N_{j,xy}=0 .
\end{equation}
We evaluate the mixed derivative once and use it with opposite signs in the two diagonal entries. The cancellation holds pointwise for any linear combination of these velocity basis functions, independently of the quadrature rule. We next impose the homogeneous velocity conditions on $\Gamma_D$ while retaining the independent cut fluxes identified in Section~\ref{subsec:space}.

\subsection{Boundary enforcement and independent flux modes}
\label{subsec:rings}

The homogeneous velocity condition in (\ref{eq:decomp}) fixes the gradient of $\psihom$ on $\Gamma_D$ but leaves its value on each obstacle free. To enforce the gradient condition, we multiply each local function $\widetilde N_j$ from Section~\ref{subsec:rk} by a common wall factor \citep{rvachev1995rfunctions},
\begin{equation}\label{eq:wall_factor}
 B=\kappa_B\prod_\ell s_w(d_\ell/\sigma_\ell)^2 .
\end{equation}
Here $d_\ell\geq0$ is a smooth distance function or approximation that vanishes on boundary $\ell$, $\sigma_\ell$ sets the transition length and $\kappa_B$ is a normalisation constant. The product includes all prescribed-velocity boundaries and excludes the open outlet. We use $s_w(\tau)=\tanh\tau$ or $s_w(\tau)=1-(1-\mathrm{clip}(\tau,0,1))^5$. Since $s_w(0)=0$, squaring each factor makes both $B$ and $\nabla B$ vanish on $\Gamma_D$. Hence
\begin{equation}\label{eq:wall_gradient}
 \nabla(B\widetilde N_j)=\widetilde N_j\nabla B+B\nabla\widetilde N_j=\bm0
 \qquad\text{on }\Gamma_D .
\end{equation}

The modified local space $V_h^0=\mathrm{span}\{B\widetilde N_j\}_{j=1}^{N_{\rm cent}}$ retains a weighted form of the reproduction property (\ref{eq:moment_jet}),
\begin{equation}\label{eq:weighted_reproduction}
 \sum_j B(\bm x)\widetilde N_j(\bm x)q(\bm x_j)=B(\bm x)q(\bm x)
 \qquad\text{for all }q\in\mathcal P_3 .
\end{equation}
However, every function in $V_h^0$ also vanishes on every component of $\Gamma_D$. For a cut $\mathcal C_m$ from the outer Dirichlet boundary to obstacle $m$, (\ref{eq:cut}) therefore gives
\begin{equation}\label{eq:zero_cut_flux}
 \int_{\mathcal C_m}\gradperp \zeta_h\cdot\bm n_{\mathcal C_m}\,\dd s=0
 \qquad\text{for all }\zeta_h\in V_h^0 .
\end{equation}
With this space alone, the prescribed extension would determine the net flux across each cut, regardless of how finely we resolve the flow.

To restore the $k$ independent fluxes, we add one scalar function $\eta_m$ per obstacle, with
\begin{equation}\label{eq:flux_mode_traces}
 \eta_m|_{\Gamma_n}=\delta_{mn}\quad(1\leq n\leq k),\qquad
 \eta_m|_{\Gamma_0\cap\Gamma_D}=0,\qquad
 \nabla\eta_m|_{\Gamma_D}=\bm0 .
\end{equation}
The full discrete streamfunction is then
\begin{equation}\label{eq:trial_space}
 \psi_h=\psi_{\rm ext}+
 \underbrace{\sum_{j=1}^{N_{\rm cent}}c_j B\widetilde N_j
       +\sum_{m=1}^{k}c_{\eta,m}\eta_m}_{\psihom}.
\end{equation}
Each $\gradperp\eta_m$ preserves the prescribed boundary velocities and carries unit flux across $\mathcal C_m$ and zero flux across the other cuts. Thus $c_{\eta,m}$ is the flux of $\uhom$ across $\mathcal C_m$, measured relative to the extension. With one row per cut and the basis functions ordered as in (\ref{eq:trial_space}), the cut-flux matrix for $\uhom$ is
\begin{equation}\label{eq:cut_flux_matrix}
 \mathsf F=\big[\,0_{k\times N_{\rm cent}}\;\; I_k\,\big],
 \qquad \mathrm{rank}(\mathsf F)=k .
\end{equation}
Each added scalar mode can increase the rank by at most one. Hence $k$ modes are necessary and sufficient for a linear enrichment of $V_h^0$ to represent arbitrary values of the $k$ cut fluxes. With all fluxes free, $N_{\rm dof}=N_{\rm cent}+k$.

For a cylinder of radius $R_m$ centred at $\bm X_m$, we realise $\eta_m$ as a radial ring of width $\ell_m$. With $r_m=|\bm x-\bm X_m|$, we set
\begin{equation}\label{eq:profile}
\begin{aligned}
 \eta_m&=P(\tau_m),\qquad P(s)=(1-s)^4(1+4s),\\
 \tau_m&=\mathrm{clip}((r_m-R_m)/\ell_m,0,1).
\end{aligned}
\end{equation}
The profile decreases from $P(0)=1$ to $P(1)=0$, with $P'(s)=-20s(1-s)^3$ vanishing at both ends. The velocity $\gradperp\eta_m$ is purely tangential and vanishes at the cylinder surface and the outer edge of the ring. Its integral across the ring confirms the unit-flux normalisation for every width,
\begin{equation}\label{eq:ring_unit_flux}
 \int_{R_m}^{R_m+\ell_m}
       -\frac{P'(\tau_m)}{\ell_m}\,\dd r_m
       =P(0)-P(1)=1 .
\end{equation}

To keep ring $m$ clear of the other prescribed-velocity boundaries, we choose
\begin{equation}\label{eq:overlap_cond}
\begin{aligned}
 R_m+\ell_m &< \mathrm{dist}(\bm X_m,\Gamma_0\cap\Gamma_D),\\
 R_m+\ell_m &< |\bm X_m-\bm X_n|-R_n\quad(n\ne m).
\end{aligned}
\end{equation}
For two cylinders separated by a surface gap $g$, the second condition requires $\ell_1<g$ and $\ell_2<g$ individually. Their supports may overlap in the fluid when $\ell_1+\ell_2>g$ (Fig.~\ref{fig:jfm_perf}\textit{a}). Such overlap leaves the boundary values of both rings, and hence $\mathsf F$, unchanged.

A narrower ring concentrates the same unit flux in a thinner layer. To quantify the resulting viscous stiffness, consider a complete annulus and write $R=R_m$, $\ell=\ell_m$, $r=r_m$ and $\eta=\eta_m$. The Hessian $D^2\eta$ has radial and tangential eigenvalues $\eta''(r)$ and $\eta'(r)/r$. Rotation preserves its Frobenius norm, so $|\nabla\gradperp\eta|_F^2=(\eta'')^2+(\eta'/r)^2$. Substituting $r=R+\ell s$ gives
\begin{equation}\label{eq:stiffness}
\begin{aligned}
 \|\nabla\gradperp\eta\|_{L^2}^2
 &=2\pi\int_R^{R+\ell}\!
       \left[r(\eta'')^2+\frac{(\eta')^2}{r}\right]\dd r\\
 &=\frac{2\pi}{\ell^3}\int_0^1 (R+\ell s)(P''(s))^2\,\dd s
   +\frac{2\pi}{\ell}\int_0^1\frac{(P'(s))^2}{R+\ell s}\,\dd s\\
 &=\frac{2\pi R}{\ell^3}\int_0^1 (P''(s))^2\,\dd s
       +O(\ell^{-2})
\end{aligned}
\end{equation}
as $\ell/R\to0$. This estimate concerns a single basis function. To see how the local space can redistribute its velocity, consider two admissible rings $\eta_m^{(1)}$ and $\eta_m^{(2)}$ for the same obstacle. Their difference has zero value and gradient on $\Gamma_D$, and its rotated gradient carries zero flux across every cut $\mathcal C_n$. If $\eta_m^{(1)}-\eta_m^{(2)}\in V_h^0$, the local coefficients can absorb the difference exactly and either ring gives the same enriched space. At finite resolution, the accuracy with which $V_h^0$ represents this difference can depend on the ring widths. Equation~(\ref{eq:stiffness}) alone therefore cannot predict the gap-flux error. We examine the effect of ring width in Section~\ref{subsec:twincyl}.

\subsection{ALE formulation and Galerkin discretisation of the momentum equations}
\label{subsec:ale}

We now derive the evolution equations for the local and flux coefficients in (\ref{eq:trial_space}). Let $\bm\varphi_i$ denote the rotated gradients of $B\widetilde N_j$ and $\eta_m$, ordered as in that equation, and collect their coefficients in $\bm c$. The discrete velocity is
\begin{equation}\label{eq:ale_velocity}
 \bm u_h(\bm x,t)=\bm u_{\rm ext}(\bm x,t)
 +\underbrace{\sum_{i=1}^{N_{\rm dof}}c_i(t)\bm\varphi_i(\bm x,t)}_{\uhom(\bm x,t)} .
\end{equation}
When the point cloud moves, both the basis functions and the quadrature weights can change. We use an arbitrary Lagrangian--Eulerian (ALE) description to account for these changes in the Galerkin formulation.

\subsubsection{Boundary extension and motion of the point cloud}

For translating cylinders, we write $\bm u_{\rm ext}=\bm u_{\rm body}+\bm u_{\rm outer}$, where
\begin{equation}\label{eq:bodyext}
 \bm u_{\rm body}=\gradperp\sum_{m=1}^{k}
 \big[U_m(y-Y_m)-V_m(x-X_m)\big]\eta_m^{\rm ext}.
\end{equation}
The extension rings $\eta_m^{\rm ext}$ satisfy the same trace conditions (\ref{eq:flux_mode_traces}) as the flux rings $\eta_m$, but their widths can be chosen independently. On $\Gamma_m$ only the derivative of the linear factor in term $m$ survives, giving $\bm u_{\rm body}=\bm U_m$. The divergence-free extension $\bm u_{\rm outer}$ of any prescribed outer boundary velocity vanishes on the obstacles. Once the extension is chosen, the prescribed velocities determine $\bm u_{\rm ext}$ independently of the unknown flux coefficients $c_{\eta,m}$.

For the oscillating cylinder, we translate nearby centres and quadrature points with the body to preserve their spacing relative to the wall. Points far from the cylinder remain fixed. Let $\bm d(t)=\bm X_1(t)-\bm X_1(0)$, with $\bm X_1(0)=\bm0$. We map a reference point $\bm\xi$ to its current position using the profile $P$ in (\ref{eq:profile}),
\begin{equation}\label{eq:map}
\begin{aligned}
 \bm x(\bm\xi,t)&=\bm\xi+\chi(|\bm\xi|)\bm d(t),\\
 \chi(r)&=P\big(\mathrm{clip}((r-r_a)/(r_b-r_a),0,1)\big).
\end{aligned}
\end{equation}
The map is a rigid translation for $r\le r_a$ and the identity for $r\ge r_b$. Its deformation gradient is $I+\bm d(\nabla_\xi\chi)^\TT$. Denote its determinant by $J$ and differentiation at fixed $\bm\xi$ by $D_t^\xi$. The point velocity $\bm w=D_t^\xi\bm x$ and the quadrature weights $w_q$ satisfy
\begin{equation}\label{eq:jac}
\begin{aligned}
 J&=1+\bm d\cdot\nabla_\xi\chi,\qquad \bm w=\chi\dot{\bm d},\\
 w_q(t)&=J(\bm\xi_q,t)w_q^0,\qquad
 \dot w_q=w_q(\nabla\cdot\bm w)_q .
\end{aligned}
\end{equation}
Here $w_q^0$ is the reference weight and the subscript $q$ denotes evaluation at $\bm x_q=\bm x(\bm\xi_q,t)$. The weight derivative follows from $\dot J=J\nabla\cdot\bm w$, with the divergence taken in physical coordinates. The condition $|\bm d|\max|\chi'|<1$ suffices to keep $J>0$.

\subsubsection{Galerkin formulation and pressure elimination}

Since $D_t^\xi=\partial_t+\bm w\cdot\nabla$, fluid advection relative to the moving points has velocity $\bm u-\bm w$. The momentum equation in (\ref{eq:ns}) becomes
\begin{equation}\label{eq:ale_momentum}
 D_t^\xi\bm u+((\bm u-\bm w)\cdot\nabla)\bm u
 =-\nabla p+\nu\nabla^2\bm u+\bm f .
\end{equation}
For the discrete velocity (\ref{eq:ale_velocity}), set $\urel=\bm u_h-\bm w$. The chain rule gives
\begin{equation}\label{eq:chain}
\begin{aligned}
 \partial_t\bm u_h+(\bm u_h\cdot\nabla)\bm u_h
 &=D_t^\xi\bm u_h+(\urel\cdot\nabla)\bm u_h,\\
 D_t^\xi\uhom&=\sum_j\big(\dot c_j\bm\varphi_j+c_j D_t^\xi\bm\varphi_j\big).
\end{aligned}
\end{equation}
Even at fixed coefficients, the basis can change along a point trajectory because the relative positions of neighbouring centres vary in the transition region $r_a<r<r_b$.

At each time we test (\ref{eq:ale_momentum}) with $\bm z\in\mathrm{span}\{\bm\varphi_i\}_{i=1}^{N_{\rm dof}}$. Every such field is divergence-free by (\ref{eq:solenoidal_basis}) and vanishes on $\Gamma_D$. Write $(\cdot,\cdot)$ for the inner product over $\Omega(t)$ and $\langle\cdot,\cdot\rangle$ for a boundary integral. Integration by parts gives
\begin{equation}\label{eq:pressure_ibp}
\begin{aligned}
 (\nabla p,\bm z)
 &=-(p,\nabla\cdot\bm z)+\langle p\bm n,\bm z\rangle_{\partial\Omega(t)}
   =\langle p\bm n,\bm z\rangle_{\Gamma_{\rm out}},\\
 (\nabla^2\bm u_h,\bm z)
 &=-(\nabla\bm u_h,\nabla\bm z)
   +\langle(\nabla\bm u_h)\bm n,\bm z\rangle_{\Gamma_{\rm out}} .
\end{aligned}
\end{equation}
The volume pressure term thus vanishes before quadrature. With $\bm u_h$ as the trial velocity, the Galerkin equations read
\begin{equation}\label{eq:ale_weak}
\begin{aligned}
 &(D_t^\xi\bm u_h,\bm z)+((\urel\cdot\nabla)\bm u_h,\bm z)
       +\nu(\nabla\bm u_h,\nabla\bm z)\\
 &\qquad=(\bm f,\bm z)+
 \langle(\nu\nabla\bm u_h-pI)\bm n,\bm z\rangle_{\Gamma_{\rm out}} .
\end{aligned}
\end{equation}
Pressure enters only through the natural boundary term at an open outlet \citep{heywood1996artificial}. Its form follows from the vector Laplacian in (\ref{eq:ns}). In a closed domain $\Gamma_{\rm out}$ is empty.

\subsubsection{Energy-consistent convection and outlet treatment}

We split the advected velocity into $\uhom$ and $\bm u_{\rm ext}$, retaining the full relative velocity $\urel$ in both advection terms. We leave $(\urel\cdot\nabla)\bm u_{\rm ext}$ in strong form and rewrite the advection of $\uhom$ to account for the changing quadrature weights.

Define $\mathcal A(\bm b,\bm z)=((\urel\cdot\nabla)\bm b,\bm z)$. Since $\nabla\cdot\bm u_h=0$, we have $\nabla\cdot\urel=-\nabla\cdot\bm w$. Integrating $\nabla\cdot[\urel(\uhom\cdot\bm z)]$ over $\Omega(t)$ therefore gives
\begin{equation}\label{eq:ibp}
\begin{aligned}
 \mathcal A(\uhom,\bm z)+\mathcal A(\bm z,\uhom)
 &=((\nabla\cdot\bm w)\uhom,\bm z)\\
 &\quad+\langle(\urel\cdot\bm n)\uhom,\bm z\rangle_{\Gamma_{\rm out}} .
\end{aligned}
\end{equation}
We average the original and integrated forms of $\mathcal A(\uhom,\bm z)$, retaining half the outlet integral. With the same quadrature $(\bm b,\bm z)_Q=\sum_q w_q\bm b_q\cdot\bm z_q$ in all volume terms, the bulk contribution is
\begin{equation}\label{eq:skew_conv}
\begin{aligned}
 2c_{\rm skew,Q}(\urel,\uhom,\bm z)
 &=((\urel\cdot\nabla)\uhom,\bm z)_Q\\
 &\quad-((\urel\cdot\nabla)\bm z,\uhom)_Q\\
 &\quad+((\nabla\cdot\bm w)\uhom,\bm z)_Q .
\end{aligned}
\end{equation}
Only the first two terms form a skew-symmetric pair. For $\bm z=\uhom$ they cancel pointwise, leaving the geometric correction with a positive sign. Using (\ref{eq:jac}) gives
\begin{equation}\label{eq:energy}
\begin{aligned}
 &(D_t^\xi\uhom,\uhom)_Q+c_{\rm skew,Q}(\urel,\uhom,\uhom)\\
 &\qquad=\sum_q w_q(D_t^\xi\uhom)_q\cdot(\uhom)_q
        +\tfrac12\sum_q\dot w_q|(\uhom)_q|^2\\
 &\qquad=\frac{\dd}{\dd t}\left(\tfrac12\sum_q w_q|(\uhom)_q|^2\right).
\end{aligned}
\end{equation}
Thus the geometric term accounts exactly for the change in the integration weights. This identity concerns the semi-discrete kinetic energy of $\uhom$. The extension, forcing, viscosity and outlet also contribute to its balance.

At a fixed outlet $\bm w=\bm0$, so the normal advecting speed is $s=\bm u_h\cdot\bm n$. With $s^\pm=\max(\pm s,0)$, we impose the natural condition with backflow stabilisation \citep{braack2014directional}
\begin{equation}\label{eq:outlet_condition}
 (\nu\nabla\bm u_h-pI)\bm n=-\tfrac12 s^-\uhom .
\end{equation}
Moving this term to the left of (\ref{eq:ale_weak}) and adding half the boundary integral in (\ref{eq:ibp}) gives
\begin{equation}\label{eq:outlet_form}
 b_{\rm out}(\uhom,\bm z)
 =\tfrac12\langle(s+s^-)\uhom,\bm z\rangle_{\Gamma_{\rm out}}
 =\tfrac12\langle s^+\uhom,\bm z\rangle_{\Gamma_{\rm out}} .
\end{equation}
Hence $b_{\rm out}(\uhom,\uhom)\geq0$ even when part of the outlet experiences backflow. We set $b_{\rm out}=0$ in a closed domain.

\subsubsection{Semi-discrete momentum equations}

Collecting the acceleration of the extension with the body force, we define
\begin{equation}\label{eq:effective_force}
 \bm f_e=\bm f-D_t^\xi\bm u_{\rm ext}
                -(\urel\cdot\nabla)\bm u_{\rm ext}.
\end{equation}
Although the extension is prescribed, $\bm f_e$ depends on $\bm c$ through $\urel$. Substituting (\ref{eq:ale_velocity}) into (\ref{eq:ale_weak}) and using (\ref{eq:skew_conv}) and (\ref{eq:outlet_form}) yields
\begin{equation}\label{eq:ale_semidiscrete}
\begin{aligned}
 &(D_t^\xi\uhom,\bm z)_Q+c_{\rm skew,Q}(\urel,\uhom,\bm z)
   +\nu(\nabla\uhom,\nabla\bm z)_Q+b_{\rm out}(\uhom,\bm z)\\
 &\qquad=(\bm f_e,\bm z)_Q-\nu(\nabla\bm u_{\rm ext},\nabla\bm z)_Q .
\end{aligned}
\end{equation}

To assemble these equations at $N_q$ volume quadrature points, we define the $N_q\times N_{\rm dof}$ evaluation matrices
\begin{equation}\label{eq:ale_evaluation}
 (E_\mu)_{qi}=(\bm\varphi_i)_\mu(\bm x_q,t),\qquad
 (G_{\mu\gamma})_{qi}=\partial_\gamma(\bm\varphi_i)_\mu(\bm x_q,t),
 \qquad \mu,\gamma\in\{1,2\}.
\end{equation}
Then $E_\mu\bm c$ and $G_{\mu\gamma}\bm c$ sample $(\uhom)_\mu$ and $\partial_\gamma(\uhom)_\mu$, respectively, with $G_{22}=-G_{11}$ by (\ref{eq:solenoidal_basis}). With $\mathsf W=\mathrm{diag}(w_q)$, the mass, viscous stiffness and basis-motion matrices are
\begin{equation}\label{eq:matrices}
\begin{aligned}
 M&=\sum_\mu E_\mu^\TT\mathsf W E_\mu,\qquad
 K=\sum_{\mu,\gamma}G_{\mu\gamma}^\TT\mathsf W G_{\mu\gamma},\\
 C_\xi&=\sum_\mu E_\mu^\TT\mathsf W\dot E_\mu .
\end{aligned}
\end{equation}
Here $\dot E_\mu$ differentiates the basis values along the moving quadrature points. In (\ref{eq:chain}) the time derivative acts on the trial field before testing. It therefore gives $M\dot{\bm c}+C_\xi\bm c$. Differentiating $M\bm c$ would also differentiate the tests and weights, as seen from
\begin{equation}\label{eq:ale_mass_rate}
 \dot M=C_\xi^\TT+C_\xi+D_w,\qquad
 D_w=\sum_\mu E_\mu^\TT\dot{\mathsf W}E_\mu .
\end{equation}
Since $M$ is symmetric, the product rule gives
\begin{equation}\label{eq:ale_matrix_energy}
 \frac{\dd}{\dd t}\left(\tfrac12\bm c^\TT M\bm c\right)
 =\bm c^\TT(M\dot{\bm c}+C_\xi\bm c)
   +\tfrac12\bm c^\TT D_w\bm c .
\end{equation}
The last term is precisely the geometric contribution in (\ref{eq:energy}).

Taking $\bm z=\bm\varphi_i$ in (\ref{eq:ale_semidiscrete}) for each $i$ and retaining the viscous stiffness term on the left gives
\begin{equation}\label{eq:ode}
\begin{aligned}
 M\dot{\bm c}+\nu K\bm c&=\bm r(t,\bm c),\\
 r_i&=(\bm f_e,\bm\varphi_i)_Q-(C_\xi\bm c)_i
   -\nu(\nabla\bm u_{\rm ext},\nabla\bm\varphi_i)_Q\\
 &\quad-c_{\rm skew,Q}(\urel,\uhom,\bm\varphi_i)
          -b_{\rm out}(\uhom,\bm\varphi_i).
\end{aligned}
\end{equation}
With all cut fluxes free, (\ref{eq:ode}) comprises $N_{\rm cent}+k$ coupled scalar equations. Testing with $\gradperp\eta_m$ supplies the equation for each flux relative to the boundary extension. The fluxes thus evolve together with the local coefficients under the same momentum balance. We exploit the symmetry of $M$ and $K$ in the exponential step described next.

\subsection{Exponential time integration in the divergence-free space}
\label{subsec:semigroup}

As the point cloud is refined, the fastest viscous modes in (\ref{eq:ode}) can severely restrict the time step of an explicit scheme. We integrate Stokes diffusion exponentially and use a second-order exponential Runge--Kutta scheme for the full system \citep{cox2002exponential,hochbruck2010exponential}. The local and flux coefficients advance together. At every stage, the velocity reconstructed from (\ref{eq:ale_velocity}) is divergence-free and satisfies the prescribed boundary velocities without a pressure projection.

\subsubsection{Stokes diffusion and the mass-matrix transformation}

Consider first a fixed geometry and retain only the homogeneous viscous term in (\ref{eq:ode}). With positive quadrature weights and linearly independent sampled velocity basis functions, (\ref{eq:matrices}) gives a symmetric positive definite $M$ and a symmetric positive semidefinite $K$. The discrete Stokes operator $M^{-1}K$ acts on the entire divergence-free space, including the flux modes. For a generalised eigenmode $a_j(t)\bm v_j$, we have
\begin{equation}\label{eq:stokes_modes}
 K\bm v_j=\lambda_j M\bm v_j,\qquad
 \dot a_j=-\nu\lambda_j a_j,\qquad
 a_j(t+\Delta t)=e^{-\nu\lambda_j\Delta t}a_j(t).
\end{equation}
Forward Euler would require $\nu\lambda_{\max}\Delta t\leq 2$. The exponential factor in (\ref{eq:stokes_modes}) lies in $(0,1]$ for every $\Delta t\geq0$. This removes the explicit stability restriction from the linear diffusion step. Advection, boundary motion and accuracy still constrain the choice of $\Delta t$.

Although $M^{-1}K$ is self-adjoint in the $M$-inner product, it need not be symmetric in Euclidean coordinates. Choose a factor $T$ such that $T^\TT T=M$ and set $\bm y=T\bm c$. The homogeneous diffusion equation becomes
\begin{equation}\label{eq:stokes_symmetric}
 \dot{\bm y}=-L\bm y,\qquad L=\nu T^{-\TT}KT^{-1}=L^\TT .
\end{equation}
In these coordinates, the kinetic energy of $\uhom$ and its rate of change under viscous diffusion are
\begin{equation}\label{eq:stokes_energy}
\begin{aligned}
 \tfrac12\|\bm y\|_2^2
 &=\tfrac12\bm c^\TT M\bm c=\tfrac12(\uhom,\uhom)_Q,\\
 \frac{\dd}{\dd t}\left(\tfrac12\|\bm y\|_2^2\right)
 &=-\bm y^\TT L\bm y=-\nu\bm c^\TT K\bm c\leq0 .
\end{aligned}
\end{equation}

To construct $T$, we first normalise the sampled velocity basis functions in the quadrature norm. This gives $\bm\Lambda=\mathrm{diag}(M)^{-1/2}$ and $\widehat M=\bm\Lambda M\bm\Lambda$ with unit diagonal. A permutation $\widetilde P$ reorders the local coefficients to reduce fill in the sparse Cholesky factorisation and leaves the $k$ flux coefficients last. The resulting block factorisation is
\begin{equation}\label{eq:schur}
\begin{aligned}
 \widetilde P\widehat M\widetilde P^\TT
 &=\begin{pmatrix} A & B_r\\ B_r^\TT & D_r\end{pmatrix}
   =\mathcal L\mathcal L^\TT,\qquad
 \mathcal L=\begin{pmatrix} L_a&0\\ Z^\TT&L_r\end{pmatrix},\\
 A&=L_a L_a^\TT,\qquad Z=L_a^{-1}B_r,\qquad
 L_rL_r^\TT=D_r-Z^\TT Z .
\end{aligned}
\end{equation}
Here $A$ couples the local functions and $B_r$ couples them to the rings. Once $A$ has been factored, the Schur complement requires $k$ triangular solves and the inner products between the columns of $Z$. The remaining dense factorisation has size $k\times k$ and disappears for $k=0$. The corresponding Schur complement of the unscaled mass matrix determines the minimum velocity perturbation required to impose a flux in Section~\ref{subsec:gapflow}. From (\ref{eq:schur}) we obtain
\begin{equation}\label{eq:mass_transform}
 T=\mathcal L^\TT\widetilde P\bm\Lambda^{-1},\qquad T^\TT T=M .
\end{equation}

\subsubsection{A frozen Stokes operator for moving boundaries}

On a moving cloud, a continuously varying transformation $\bm y=T(t)\bm c$ would introduce $\dot T(t)\bm c$ into $\dot{\bm y}$. Instead, on $[t_n,t_{n+1}]$ we use a single transformation evaluated at the midpoint,
\begin{equation}\label{eq:midpoint_transform}
 t_*=t_n+\tfrac12\Delta t,\qquad T_*=T(t_*),\qquad
 \bm y(t)=T_*\bm c(t),\qquad T_*^\TT T_*=M_* .
\end{equation}
A subscript $*$ denotes evaluation at $t_*$. The quantity $\tfrac12\|\bm y(t)\|_2^2=\tfrac12\bm c(t)^\TT M_*\bm c(t)$ agrees with the instantaneous kinetic energy in (\ref{eq:ale_matrix_energy}) at $t_*$. Away from the midpoint the two can differ because the instantaneous mass matrix is $M(t)$.

We retain the full time dependence of (\ref{eq:ode}) in the coefficient derivative
\begin{equation}\label{eq:full_rhs}
 \dot{\bm c}=\mathcal F(t,\bm c)
 =M(t)^{-1}\big[\bm r(t,\bm c)-\nu K(t)\bm c\big].
\end{equation}
At each stage we solve the mass system on the instantaneous geometry, including the basis motion and the ALE convection terms in $\bm r$.

For a closed domain or an explicitly treated outlet we set $B_0=0$. In the fixed channel we may include a linear part of (\ref{eq:outlet_form}) in the exponential. Splitting $s^+=u_P+(s^+-u_P)$ about the non-negative reference Poiseuille speed $u_P(y)$ gives the symmetric positive semidefinite contribution
\begin{equation}\label{eq:outlet_matrix}
 B_0=\tfrac12\sum_\mu E_{{\rm out},\mu}^\TT
       \mathsf W_{\rm out} U_P E_{{\rm out},\mu},\qquad
 U_P=\mathrm{diag}\big(u_P(y_q)\big),
\end{equation}
where $E_{{\rm out},\mu}$ and $\mathsf W_{\rm out}$ are the velocity evaluation and weight matrices at the outlet quadrature points. The full outlet term remains in $\mathcal F$ for either choice of $B_0$.

With $H_*=\nu K_*+B_0$, we add and subtract the same linear term in $\dot{\bm y}=T_*\mathcal F(t,T_*^{-1}\bm y)$ to obtain
\begin{equation}\label{eq:semigroup_ode}
\begin{aligned}
 \dot{\bm y}&=-L_*\bm y+\bm g(t,\bm y),\qquad
 L_*=T_*^{-\TT}H_*T_*^{-1},\\
 \bm g(t,\bm y)&=T_*\mathcal F(t,T_*^{-1}\bm y)+L_*\bm y .
\end{aligned}
\end{equation}
This split is algebraically exact. The remainder $\bm g$ includes the difference between the instantaneous and frozen diffusion operators. On a fixed geometry it reduces to $T_*^{-\TT}[\bm r(t,\bm c)+B_0\bm c]$, so only the outlet contribution proportional to $s^+-u_P$ remains in $\bm g$ when (\ref{eq:outlet_matrix}) is used.

\subsubsection{Second-order exponential Runge--Kutta integration}

Let $\mathcal Z=-\Delta t L_*$ and $\bm y_n=T_*\bm c_n$. Variation of constants in (\ref{eq:semigroup_ode}) gives
\begin{equation}\label{eq:voc}
 \bm y(t_{n+1})=e^{\mathcal Z}\bm y_n
 +\Delta t\int_0^1 e^{(1-\theta)\mathcal Z}
 \bm g(t_n+\theta\Delta t,\bm y(t_n+\theta\Delta t))\,\dd\theta .
\end{equation}
Integrating the kernel against $1$ and $\theta$ introduces the two functions
\begin{equation}\label{eq:phi_functions}
\begin{aligned}
 \varphi_1(z)&=\int_0^1 e^{(1-\theta)z}\,\dd\theta
       =\frac{e^z-1}{z},\qquad &\varphi_1(0)&=1,\\
 \varphi_2(z)&=\int_0^1 e^{(1-\theta)z}\theta\,\dd\theta
       =\frac{e^z-1-z}{z^2}, &\varphi_2(0)&=\tfrac12 .
\end{aligned}
\end{equation}
The integral definitions also apply to matrix arguments, including singular matrices.

Holding the remainder fixed at $\bm g_n=\bm g(t_n,\bm y_n)$ gives the exponential Euler predictor
\begin{equation}\label{eq:etd_predictor}
\begin{aligned}
 \bm y_{n+1}^{\rm p}
 &=e^{\mathcal Z}\bm y_n+\Delta t\,\varphi_1(\mathcal Z)\bm g_n\\
 &=\bm y_n+\Delta t\,\varphi_1(\mathcal Z)T_*\mathcal F(t_n,\bm c_n).
\end{aligned}
\end{equation}
The second line follows from $e^{\mathcal Z}-I=\mathcal Z\varphi_1(\mathcal Z)$ and (\ref{eq:semigroup_ode}). It avoids a separate evaluation of $e^{\mathcal Z}\bm y_n$.

We transform the prediction back to $\bm c_{n+1}^{\rm p}=T_*^{-1}\bm y_{n+1}^{\rm p}$ and evaluate $\bm g_{n+1}^{\rm p}=\bm g(t_{n+1},\bm y_{n+1}^{\rm p})$ on the endpoint geometry. Replacing the remainder in (\ref{eq:voc}) by its linear interpolant $\bm g_n+\theta(\bm g_{n+1}^{\rm p}-\bm g_n)$ gives the ETD2RK correction \citep{cox2002exponential,hochbruck2010exponential},
\begin{equation}\label{eq:etd2rk}
\begin{aligned}
 \bm y_{n+1}
 &=\bm y_{n+1}^{\rm p}
   +\Delta t\,\varphi_2(\mathcal Z)(\bm g_{n+1}^{\rm p}-\bm g_n),\\
 \bm c_{n+1}&=T_*^{-1}\bm y_{n+1}.
\end{aligned}
\end{equation}
Algorithm~\ref{alg:etd2rk} summarises the two evaluations of $\mathcal F$ and the two matrix-function actions per step.
\begin{algorithm}[!htbp]
\caption{One ETD2RK step in the divergence-free space}\label{alg:etd2rk}
\begin{algorithmic}[1]
\Require Coefficients $\bm c_n$, time $t_n$, step size $\Delta t$ and prescribed boundary data and outlet split $B_0$.
\State Set $t_{n+1}=t_n+\Delta t$ and $t_*=t_n+\Delta t/2$.
\State Construct or reuse $T_*$ and $H_*=\nu K_*+B_0$ at $t_*$ and set $L_*=T_*^{-\TT}H_*T_*^{-1}$, $\mathcal Z=-\Delta t L_*$.
\State $\bm y_n\gets T_*\bm c_n$
\State $\dot{\bm y}_n\gets T_*\mathcal F(t_n,\bm c_n)$, \quad $\bm g_n\gets\dot{\bm y}_n+L_*\bm y_n$
\State $\bm y_{n+1}^{\rm p}\gets\bm y_n+\Delta t\,\varphi_1(\mathcal Z)\dot{\bm y}_n$
\State $\bm c_{n+1}^{\rm p}\gets T_*^{-1}\bm y_{n+1}^{\rm p}$
\State $\bm g_{n+1}^{\rm p}\gets T_*\mathcal F(t_{n+1},\bm c_{n+1}^{\rm p})+L_*\bm y_{n+1}^{\rm p}$
\State $\bm y_{n+1}\gets\bm y_{n+1}^{\rm p}+\Delta t\,\varphi_2(\mathcal Z)(\bm g_{n+1}^{\rm p}-\bm g_n)$
\State \Return $\bm c_{n+1}=T_*^{-1}\bm y_{n+1}$
\end{algorithmic}
\end{algorithm}

We retain $\bm c_{n+1}$ in the original basis. The ALE map preserves the centre labels, so changing $T_*$ at the next step requires no interpolation of the solution between clouds.

For a fixed spatial discretisation and sufficiently smooth data, both the predictor error at the endpoint and the interpolation error in the remainder are $O(\Delta t^2)$ when starting from the exact state. Integration over the step gives a local error of $O(\Delta t^3)$ and hence second-order convergence in time with exact matrix-function actions.

\subsubsection{Efficient evaluation of matrix functions}

Both stages require only the action of $\varphi_i(\mathcal Z)$ on a vector $\bm b$. We exploit the symmetry of $L_*$ when the geometry changes and reuse sparse factorisations when the geometry and step size are fixed.

For the oscillating cylinder, the operator changes from step to step. Starting with $\bm b/\|\bm b\|_2$ for $\bm b\ne\bm0$, symmetric Lanczos iteration constructs an orthonormal basis $V_j$ of the Krylov space spanned by $\bm b,L_*\bm b,\ldots,L_*^{j-1}\bm b$. With the symmetric tridiagonal matrix $\mathsf J_j=V_j^\TT L_*V_j$, the approximation is
\begin{equation}\label{eq:lanczos_action}
 \varphi_i(\mathcal Z)\bm b\simeq\|\bm b\|_2 V_j
          \varphi_i(-\Delta t\,\mathsf J_j)\bm e_1,\qquad i=1,2 .
\end{equation}
Each application of $L_*$ uses solves with $T_*$ and $T_*^\TT$ and a sparse multiplication by $H_*$. Section~\ref{subsec:moving} gives the stopping criterion.

For the fixed channel, substituting a diagonal Pad\'e approximant $P_m(z)/Q_m(z)$ for $e^z$ in (\ref{eq:phi_functions}) gives two rational functions with a common denominator after cancelling the removable factors at zero. The partial fractions share poles $\zeta_\ell$ and have different residues $\alpha_{i\ell}$, giving
\begin{equation}\label{eq:pade_action}
 \varphi_i(\mathcal Z)\bm b\simeq
 \sum_{\ell=1}^{m}\alpha_{i\ell}(\mathcal Z-\zeta_\ell I)^{-1}\bm b .
\end{equation}
Since $T_*^\TT T_*=M_*$, each shifted inverse satisfies
\begin{equation}\label{eq:resolvent}
 (\mathcal Z-\zeta_\ell I)^{-1}
 =T_*(-\Delta t H_*-\zeta_\ell M_*)^{-1}T_*^\TT .
\end{equation}
We can therefore solve shifted sparse systems directly in coefficient space without forming $L_*$. For a fixed geometry, time step and outlet split, both stages reuse the same factors across time steps.

\subsection{Hydrodynamic force without pressure recovery}
\label{subsec:force}

The Galerkin tests in (\ref{eq:ale_weak}) vanish on every obstacle, so the wall traction does no work against them. To extract the force on a particular obstacle, we instead test the momentum balance with a virtual unit translation of that obstacle \citep{howe1995force,john2004reference}. At unit density the Cauchy stress and the force per unit span exerted by the fluid on obstacle $m$ are
\begin{equation}\label{eq:body_traction}
 \bm\sigma=-pI+2\nu\bm\varepsilon(\bm u),\qquad
 \bm\varepsilon(\bm u)=\tfrac12\big[\nabla\bm u+(\nabla\bm u)^\TT\big],\qquad
 \bm F_m=-\int_{\Gamma_m}\bm\sigma\bm n\,\dd s .
\end{equation}
The minus sign arises because $\bm n$ points out of the fluid and into the obstacle. For incompressible flow, $\nabla\cdot[2\nu\bm\varepsilon(\bm u)]=\nu\nabla^2\bm u$ in the fluid. The physical traction on the wall involves the symmetric stress in (\ref{eq:body_traction}). To isolate $F_{m,\alpha}=\bm F_m\cdot\bm e_\alpha$ for $\alpha=x,y$, we extend the translation $\bm e_\alpha$ into the fluid by a field $\bm\chi=\bm\chi_m^{(\alpha)}$ satisfying
\begin{equation}\label{eq:force_traces}
 \nabla\cdot\bm\chi=0\quad\text{in }\Omega(t),\qquad
 \bm\chi=\bm e_\alpha\quad\text{on }\Gamma_m,\qquad
 \bm\chi=\bm0\quad\text{on }\partial\Omega(t)\setminus\Gamma_m .
\end{equation}

At a fixed instant, integration by parts leaves only the traction on $\Gamma_m$ in the boundary integral,
\begin{equation}\label{eq:stress_ibp}
\begin{aligned}
 (\nabla\cdot\bm\sigma,\bm\chi)
 &=\langle\bm\sigma\bm n,\bm\chi\rangle_{\partial\Omega(t)}
   -(\bm\sigma,\nabla\bm\chi)\\
 &=-F_{m,\alpha}-(\bm\sigma,\nabla\bm\chi).
\end{aligned}
\end{equation}
The pressure does no volume work because $\bm\chi$ is divergence-free. The symmetric viscous stress contracts only with the symmetric part of $\nabla\bm\chi$, so
\begin{equation}\label{eq:stress_work}
 (\bm\sigma,\nabla\bm\chi)
 =-(p,\nabla\cdot\bm\chi)
  +2\nu(\bm\varepsilon(\bm u),\bm\varepsilon(\bm\chi))
 =2\nu(\bm\varepsilon(\bm u),\bm\varepsilon(\bm\chi)).
\end{equation}
With the material acceleration $\bm a_{\rm mat}=\partial_t\bm u+(\bm u\cdot\nabla)\bm u$, momentum balance (\ref{eq:ns}) gives $\nabla\cdot\bm\sigma=\bm a_{\rm mat}-\bm f$. Substitution into (\ref{eq:stress_ibp}) yields
\begin{equation}\label{eq:force_identity}
 F_{m,\alpha}
 =-(\bm a_{\rm mat}-\bm f,\bm\chi)
  -2\nu(\bm\varepsilon(\bm u),\bm\varepsilon(\bm\chi)).
\end{equation}
This identity retains the pressure contribution to the total force through momentum balance. Its two volume integrals do not separately give the pressure and friction forces.

For a cylinder, we construct the two virtual translations with the ring profile (\ref{eq:profile}),
\begin{equation}\label{eq:force_tests}
 \bm\chi_m^{(x)}=\gradperp\!\big[(y-Y_m)\eta_m^{\rm test}\big],\qquad
 \bm\chi_m^{(y)}=-\gradperp\!\big[(x-X_m)\eta_m^{\rm test}\big].
\end{equation}
The rotated gradients are divergence-free. On $\Gamma_m$, $\eta_m^{\rm test}=1$ and $\nabla\eta_m^{\rm test}=\bm0$, so the linear factors give the required unit velocities as in (\ref{eq:bodyext}). We choose the test ring independently of the flux ring, keeping its support clear of all other boundaries, including the outlet. For the total discrete velocity, (\ref{eq:chain}) gives
\begin{equation}\label{eq:force_acceleration}
\begin{aligned}
 \bm a_{{\rm mat},h}
 &=D_t^\xi\bm u_h+(\urel\cdot\nabla)\bm u_h,\\
 D_t^\xi\bm u_h
 &=D_t^\xi\bm u_{\rm ext}
   +\sum_j\big(\dot c_j\bm\varphi_j+c_jD_t^\xi\bm\varphi_j\big).
\end{aligned}
\end{equation}
We compute $\dot{\bm c}$ from the instantaneous equations (\ref{eq:full_rhs}) without differencing successive time levels. For a constant prescribed flux we use the reduced equations (\ref{eq:fixed}) with $\dot c_\eta=0$. Since (\ref{eq:stress_ibp}) involves only spatial integration by parts, the motion of the test field introduces no time derivative of $\bm\chi$. Applying the volume quadrature to (\ref{eq:force_identity}) gives the numerical force
\begin{equation}\label{eq:weak_force}
 F_{m,\alpha}^{h}[\bm\chi]
 =-(\bm a_{{\rm mat},h}-\bm f,\bm\chi)_Q
  -2\nu(\bm\varepsilon(\bm u_h),\bm\varepsilon(\bm\chi))_Q .
\end{equation}
For a single cylinder we denote the computed components by $F_x$ and $F_y$.

For an exact solution of (\ref{eq:ns}), any two tests satisfying (\ref{eq:force_traces}) give the same force. Their difference $\bm z=\bm\chi^{(1)}-\bm\chi^{(2)}$ is divergence-free and vanishes on the entire boundary. At finite resolution the difference in the computed forces measures the momentum residual against $\bm z$,
\begin{equation}\label{eq:force_test_difference}
\begin{aligned}
 F_{m,\alpha}^{h}[\bm\chi^{(1)}]-F_{m,\alpha}^{h}[\bm\chi^{(2)}]
 &=-\mathcal R_h(\bm z),\\
 \mathcal R_h(\bm z)
 &=(\bm a_{{\rm mat},h}-\bm f,\bm z)_Q
   +2\nu(\bm\varepsilon(\bm u_h),\bm\varepsilon(\bm z))_Q .
\end{aligned}
\end{equation}
Varying the test-ring width thus provides a check on the force evaluation for a free flow. When a cut flux is prescribed, the reaction (\ref{eq:reaction}) can also contribute to the force difference if $\bm z$ carries flux across that cut. We therefore use the same rigid-translation tests (\ref{eq:force_tests}) for the free and constrained flows in Section~\ref{subsec:gapflow} and interpret their force difference for this choice of tests.

\section{Numerical verification and validation}
\label{sec:verification}

We first assess the spatial and temporal accuracy of the method using a manufactured solution, then examine its sensitivity to point placement in a lid-driven cavity. Introducing two stationary cylinders into the cavity allows us to vary the representation of the independent fluxes while keeping the local approximation fixed. Finally, we test the moving-boundary formulation against velocity measurements and numerical force histories for an oscillating cylinder.

\subsection{Accuracy and robustness on disordered point clouds}
\label{subsec:baseline}

\subsubsection{Spatial and temporal convergence}

On the unit square we prescribe an unsteady flow whose two spatial modes have different time dependences,
\begin{equation}\label{eq:manufactured_modes}
\begin{aligned}
 F(s,n,b)&=s^2(1-s)^2[1+0.4\sin(n\pi s+b)],\\
 \psi_1&=20F(x,2,0.3)F(y,1,-0.8),\\
 \psi_2&=20F(x,1,-0.6)F(y,3,0.4),\\
 \psi&=(1+0.35\sin 4t)\psi_1+0.42\cos(3t+0.25)\psi_2 .
\end{aligned}
\end{equation}
Both $F$ and its first derivative vanish at the endpoints, so $\bm u=\gradperp\psi$ satisfies no slip on all four walls. We set $\nu=0.01$ and $p=0$ and prescribe the body force
\begin{equation}\label{eq:manufactured_force}
 \bm f=\partial_t\bm u+(\bm u\cdot\nabla)\bm u-\nu\nabla^2\bm u .
\end{equation}
Although the wall velocity vanishes, we use a time-dependent extension in the interior,
\begin{equation}\label{eq:manufactured_extension}
 \bm u_{\rm ext}=0.17\sin(2.5t+0.3)\gradperp\psi_2 .
\end{equation}
This choice tests the time derivative, diffusion and advective cross terms involving the extension in (\ref{eq:ode}). We initialise the coefficients by an $L^2$ projection of $\bm u-\bm u_{\rm ext}$ at $t=0$.

At $T=0.5$ we evaluate the relative error on a separate quadrature rule with weights $w_j^{\rm val}$,
\begin{equation}\label{eq:relative_error}
 e(b)=
 \left(\frac{\sum_j w_j^{\rm val}|b_h(\bm x_j)-b_{\rm ref}(\bm x_j)|^2}
              {\sum_j w_j^{\rm val}|b_{\rm ref}(\bm x_j)|^2}\right)^{1/2}.
\end{equation}
For spatial convergence, $b_{\rm ref}$ is the analytic velocity or its gradient, with the Frobenius norm for the latter. At each nominal spacing $h=N_{\rm cent}^{-1/2}$ we generate two independent clouds by perturbing each coordinate by up to $0.20h$.

\begin{figure}[!t]
\centerline{\includegraphics[width=\plotspan]{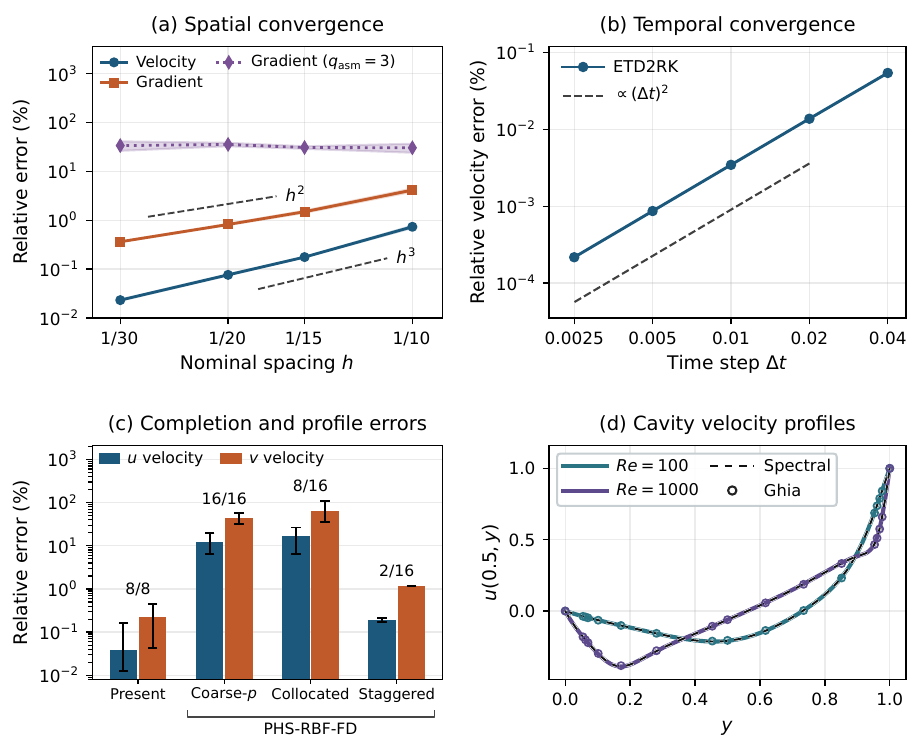}}
\caption{Accuracy on disordered point clouds. (\textit{a}) Manufactured solution at $T=0.5$. Symbols and shading give the median and range over two clouds. The solid curves use the assembly orders in Table~\ref{tab:enclosed}. The dotted curve uses $q_{\rm asm}=3$, $\Delta t=0.0025$ and order-five validation. (\textit{b}) ETD2RK errors on a fixed cloud relative to DOP853. Dashed lines in (\textit{a},\textit{b}) indicate reference slopes. (\textit{c}) Cavity flow at $\ReNum=100$. Fractions give the number of runs reaching $T=30$ out of all runs. Bars and whiskers show the median and range of centreline errors among completed runs. (\textit{d}) Horizontal velocity on the vertical centreline. Dashes denote the spectral solutions with the same regularised lid and circles the data of \citet{ghia1982high} for a uniform lid.}
\label{fig:jfm_space}
\end{figure}

\begin{table}[!b]
\caption{Manufactured solution at $T=0.5$. Spatial errors span two clouds at $\Delta t=0.005$ with order-seven validation. Temporal errors use one cloud with $N_{\rm cent}=400$, $q_{\rm asm}=8$ and order-five validation. The observed temporal order is $\log_2[e(2\Delta t)/e(\Delta t)]$.}
\label{tab:enclosed}
\centering
\small
\begin{tabular*}{\textwidth}{@{\extracolsep{\fill}}lrrr@{}}
\toprule
$N_{\rm cent}$ & $q_{\rm asm}$ & $e(\bm u)$ (\%) & $e(\nabla\bm u)$ (\%) \\
\midrule
100 & 5  & 0.6971--0.7732 & 3.839--4.451 \\
225 & 6  & 0.1746--0.1782 & 1.420--1.573 \\
400 & 8  & 0.0743--0.0784 & 0.796--0.844 \\
900 & 10 & 0.0226--0.0238 & 0.357--0.369 \\
\midrule
$\Delta t$ & Steps & $e(\bm u)$ (\%) & Temporal order \\
\midrule
0.04   & 13 & 0.054325 & --- \\
0.02   & 25 & 0.013765 & 1.981 \\
0.01   & 50 & 0.003452 & 1.995 \\
0.005  & 100 & 0.0008644 & 1.998 \\
0.0025 & 200 & 0.0002163 & 1.999 \\
\bottomrule
\end{tabular*}
\end{table}

The integrands in the Galerkin matrices contain products of derivatives of non-polynomial basis functions. Cubic reproduction alone therefore does not ensure accurate quadrature. With Gauss order fixed at $q_{\rm asm}=3$ for assembly, the gradient error remains between $26\%$ and $41\%$ on the finest clouds (Fig.~\ref{fig:jfm_space}\textit{a}). To isolate the effect of assembly, we repeated one 900-centre calculation with the same $\Delta t=0.0025$ and validation rule. Raising $q_{\rm asm}$ from 3 to 10 reduced the velocity error from $1.58\%$ to $0.0226\%$ and the gradient error from $26.35\%$ to $0.357\%$.

We therefore increase the assembly order with resolution (Table~\ref{tab:enclosed}). Least-squares fits of $\log e$ against $\log h$ for the two sequences give slopes of $3.11$--$3.15$ for velocity and $2.15$--$2.26$ for its gradient. These empirical rates under joint refinement are consistent with taking one and two derivatives, respectively, of a streamfunction approximation with cubic reproduction.

To isolate time integration error, we hold the spatial discretisation fixed and integrate the same coefficient equations with the adaptive Runge--Kutta method DOP853, using relative and absolute tolerances of $2\times10^{-12}$ and $2\times10^{-14}$. We compare the full velocities in (\ref{eq:relative_error}), so the extension cancels in the numerator but enters the reference norm. For $\Delta t=0.04$ we shorten the final step to $0.02$ to reach $T$. Halving $\Delta t$ reduces the error by a factor approaching four (Fig.~\ref{fig:jfm_space}\textit{b}), confirming second-order convergence of ETD2RK for this fixed geometry.

\subsubsection{Lid-driven cavity flow}

The cavity tests the response to a moving lid and to local variations in point spacing. We regularise the lid velocity near the upper corners of the unit square over a distance $\epsilon=0.04$,
\begin{equation}\label{eq:cavity_lid}
 u(x,1)=S(x/\epsilon)S((1-x)/\epsilon),\qquad
 S(s)=\begin{cases}
 s^3(10-15s+6s^2),&0\le s\le1,\\
 1,&s>1 .
 \end{cases}
\end{equation}
The normal velocity vanishes on the lid and the other three walls are stationary. Motivated by the corner solution of \citet{taylor1960deposition}, we take
\begin{equation}\label{eq:cavity_extension}
\begin{aligned}
 \psi_{\rm ext}&=-(1-y)y^2\prod_{j=L,R}H(\theta_j)S(r_j/\epsilon),\\
 H(\theta)&=\frac{\theta\cot\theta+a\theta-a^2}{1-a^2},\qquad a=\pi/2 .
\end{aligned}
\end{equation}
Here $r_j$ is the distance from upper corner $j$ and $\theta_j$ is measured from the lid into the fluid. The limit $H(0)=1$ recovers (\ref{eq:cavity_lid}), while $H(a)=H'(a)=0$ enforces no slip on the side walls. The factor $y^2$ enforces no slip at the bottom.

At $\ReNum=100$ we use 400 and 900 centres, perturbation bounds of $0.15h$ and $0.20h$ in each coordinate, and two realisations per combination. All eight runs reach $T=30$ with $\Delta t=0.05$. We compare $u(0.5,y)$ and $v(x,0.5)$ at 17 stations per centreline with a Legendre spectral solution using the same lid velocity. The relative $\ell^2$ errors range from $0.013\%$ to $0.161\%$ for $u$ and from $0.044\%$ to $0.452\%$ for $v$ (Fig.~\ref{fig:jfm_space}\textit{c}).

For comparison we tested three polyharmonic-spline radial basis function finite-difference (PHS-RBF-FD) projections on the eight parent clouds at $\Delta t=0.00125$ and $0.0005$. In these implementations we replaced the independently discretised pressure Laplacian of \citet{chu2023staggered} by the product of the discrete divergence and gradient. The collocated layout completed 8 of 16 runs and the staggered layout, with pressure at Delaunay vertices and velocities at edge midpoints, completed 2 of 16. All 16 runs with a coarser pressure cloud reached $T=30$, but their errors in $v$ were $31$--$56\%$. The layouts differ in the number and placement of unknowns. Completion and profile errors thus characterise robustness for the tested configurations and do not establish a general stability or efficiency ranking.

At $\ReNum=1000$ we concentrate points near the walls by applying the map $\xi\mapsto[1+\tanh(0.95(2\xi-1))/\tanh(0.95)]/2$ to each coordinate of two 1600-centre clouds perturbed by up to $0.15h$ before mapping. At $T=100$ with $\Delta t=0.01$, the errors relative to a $96^2$ Legendre solution are $0.190$--$0.206\%$ for $u$ and $0.314$--$0.339\%$ for $v$. The return flow strengthens and moves towards the bottom wall. The sampled minimum of $u(0.5,y)$ shifts from about $-0.214$ at $y=0.46$ to $-0.389$ at $y=0.17$ (Fig.~\ref{fig:jfm_space}\textit{d}). The uniform lid of \citet{ghia1982high} has discontinuous corner velocities, so we use those profiles only for visual comparison.

\subsection{Independent flux modes in a cavity with two cylinders}
\label{subsec:twincyl}

\begin{figure}[!t]
\centerline{\includegraphics[width=\plotspan]{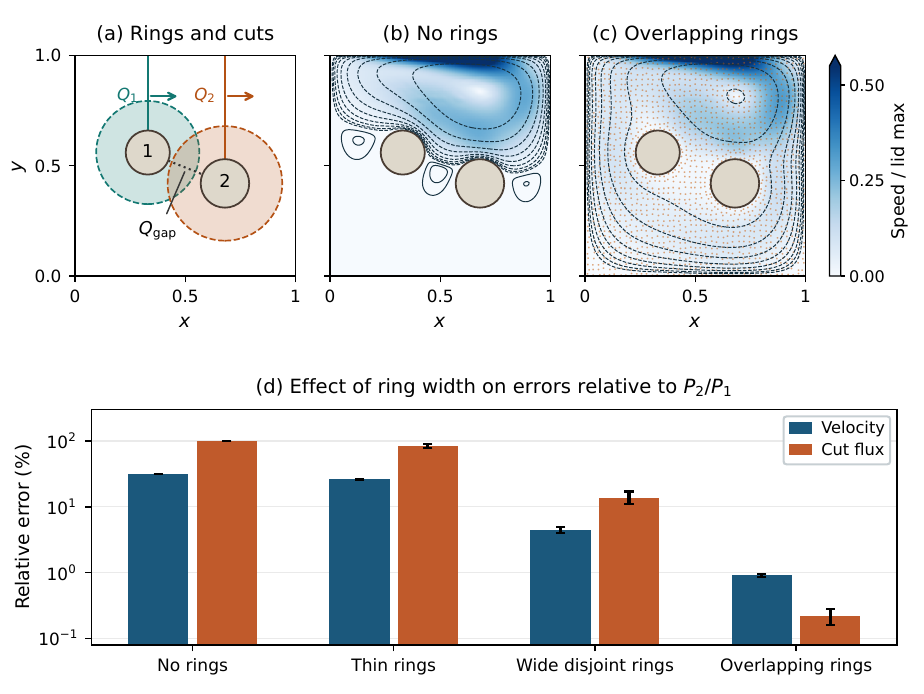}}
\caption{Two stationary cylinders in a lid-driven cavity at $\ReNum=200$. (\textit{a}) The shaded annuli show the overlapping velocity supports. Arrows indicate the positive normals for the upper cuts. The dotted segment joins the two cylinders. (\textit{b},\textit{c}) Speed and streamlines on the same 1605 centres without rings and with overlapping rings. Panel (\textit{c}) also shows the centres. (\textit{d}) Mean and range of relative errors against a curved Taylor--Hood solution. The velocity errors cover two clouds and the flux errors cover both upper cuts on both clouds.}
\label{fig:jfm_perf}
\end{figure}

We now ask whether admitting two independent fluxes suffices to predict their magnitudes on a given cloud. The lid of the unit cavity moves with speed $16x^2(1-x)^2$. Two stationary cylinders have $(X_m,Y_m,R_m)=(0.33,0.56,0.10)$ and $(0.68,0.42,0.11)$, respectively (Fig.~\ref{fig:jfm_perf}\textit{a}). The streamfunction extension vanishes on all boundaries. We orient each vertical cut from the cylinder to the lid, so positive flux is to the right. This reverses the orientation used to define $c_{\eta,m}$ in Section~\ref{subsec:space}. By (\ref{eq:cut}),
\begin{equation}\label{eq:twin_fluxes}
\begin{aligned}
 Q_m&=\int_{Y_m+R_m}^{1}u_h(X_m,y)\,\dd y=-c_{\eta,m},\qquad m=1,2,\\
 Q_{\rm gap}&=\int_{\mathcal C_{21}}\bm u_h\cdot\bm n_{\mathcal C_{21}}\,\dd s
              =c_{\eta,1}-c_{\eta,2}=Q_2-Q_1 .
\end{aligned}
\end{equation}
Here $\mathcal C_{21}$ follows the line of centres from cylinder 2 to cylinder 1. Thus the flux between the cylinders is determined by the two upper fluxes.

Starting from $41^2$ points perturbed by up to $0.20h$ in each coordinate, we remove points inside the cylinders, leaving 1600 and 1605 centres in two realisations. We solve the steady equations by Newton iteration with continuation in $\ReNum$ up to 200. We use order-six Gauss quadrature for assembly and an independent order-eight rule to evaluate the velocity error (\ref{eq:relative_error}) against a curved Taylor--Hood $P_2/P_1$ solution on 8610 triangles. The gap width is
\begin{equation}\label{eq:cylinder_gap}
 g=|\bm X_2-\bm X_1|-R_1-R_2=\sqrt{0.35^2+0.14^2}-0.21\simeq0.167 .
\end{equation}
The two wider pairs in Table~\ref{tab:twin_fluxes} have $\ell_1+\ell_2=0.158$ and $0.284$, respectively. Only the latter pair overlaps, and neither ring reaches the opposite cylinder since each $\ell_m<g$.

\begin{table}[!b]
\caption{Fluxes and relative errors at $\ReNum=200$. Fluxes are shown for the 1605-centre cloud and the finite-element reference mesh. Error ranges span both clouds and, for $Q_m$, both upper cuts. For both methods $Q_{\rm gap}$ is obtained from $Q_2-Q_1$ before rounding.}
\label{tab:twin_fluxes}
\centering
\footnotesize
\setlength{\tabcolsep}{2pt}
\begin{tabular*}{\textwidth}{@{\extracolsep{\fill}}llrrrrr@{}}
\toprule
Rings & $(\ell_1,\ell_2)$ & $10^3Q_1$ & $10^3Q_2$ & $10^3Q_{\rm gap}$ & $e(\bm u)$ (\%) & $Q_m$ error (\%)\\
\midrule
None & --- & 0 & 0 & 0 & 31.8 & 100\\
Thin & $(0.048,0.053)$ & 2.0008 & 3.7687 & 1.7679 & 26.0--26.6 & 77.9--90.1\\
Wide disjoint & $(0.078,0.080)$ & 13.4254 & 15.1389 & 1.7135 & 4.03--4.92 & 11.2--17.1\\
Overlapping & $(0.134,0.150)$ & 15.4913 & 17.0239 & 1.5326 & 0.866--0.961 & 0.161--0.280\\
\midrule
$P_2/P_1$ & --- & 15.5242 & 17.0515 & 1.5273 & --- & ---\\
\bottomrule
\end{tabular*}
\end{table}

Without rings, all three net fluxes vanish. Local recirculation remains possible, but the main circulation is confined largely above the cylinders (Fig.~\ref{fig:jfm_perf}\textit{b}) and the velocity error reaches $31.8\%$. Adding two thin rings restores rank two to the cut-flux matrix. Yet the upper fluxes remain $78$--$90\%$ too small. Their difference is much closer to the reference because the two underpredictions partly cancel. Assessing only $Q_{\rm gap}$ would obscure the error in the circulation around the pair.

All three ring pairs have the same cut-flux matrix and the same number of unknowns. What changes is the velocity distribution associated with unit flux. A thin ring concentrates this velocity in a narrow layer, with viscous stiffness proportional to $R_m\ell_m^{-3}$ as $\ell_m/R_m\to0$ by (\ref{eq:stiffness}). At finite resolution the local basis can compensate only to the extent that it resolves the difference between two ring profiles. Widening the rings while keeping them disjoint reduces the upper-flux errors to $11$--$17\%$. With the widest pair, the circulation extends below both cylinders (Fig.~\ref{fig:jfm_perf}\textit{c}), and velocity and upper-flux errors fall below $1\%$ and $0.3\%$, respectively. Width and overlap change together in the last comparison, so these results do not isolate an effect of overlap alone.

For the overlapping rings, direct integration of the velocity along $\mathcal C_{21}$ using 80 panels and ten Gauss points per panel agrees with $Q_2-Q_1$ to within $4\times10^{-14}$ on both clouds. The inter-cylinder fluxes, $0.0015326$ and $0.0015329$, differ from the finite-element estimate by about $0.4\%$, comparable to the change between the two finest reference meshes. With force-test rings of width $0.15$, the relative errors in the force vectors on the two cylinders range from $0.16\%$ to $0.27\%$. As a separate check on the steady solve, we advanced the 1605-centre system from rest with ETD2RK at $\Delta t=0.05$. By $t=40$ the relative velocity difference from the Newton solution of the same discrete equations was $2.72\times10^{-11}$.

\subsection{Flow induced by an oscillating circular cylinder}
\label{subsec:moving}

\subsubsection{Prescribed motion and numerical implementation}

We next consider the experiment of \citet{dutsch1998low}, in which a circular cylinder of diameter $D$ oscillates horizontally in an otherwise quiescent fluid. With period $T$, angular frequency $\omega=2\pi/T$, phase $\theta=\omega t$ and $U_{\max}=\omega A$, the prescribed motion is
\begin{equation}\label{eq:osc_motion}
 X_1=-A\sin\theta,\qquad U_1=-U_{\max}\cos\theta,\qquad
 \dot U_1=\omega U_{\max}\sin\theta,\qquad Y_1=V_1=0 .
\end{equation}
The Reynolds and Keulegan--Carpenter numbers are
\begin{equation}\label{eq:osc_parameters}
 \ReNum=\frac{U_{\max}D}{\nu}=100,\qquad
 \KCNum=\frac{U_{\max}T}{D}=\frac{2\pi A}{D}=5 .
\end{equation}
The cylinder thus travels $2A=1.59D$ between reversals. We start from rest at the rightmost position at $t=-T/4$ and integrate to $5T$ with $\Delta t=T/180$.

\begin{figure}[!t]
\centerline{\includegraphics[width=\plotspan]{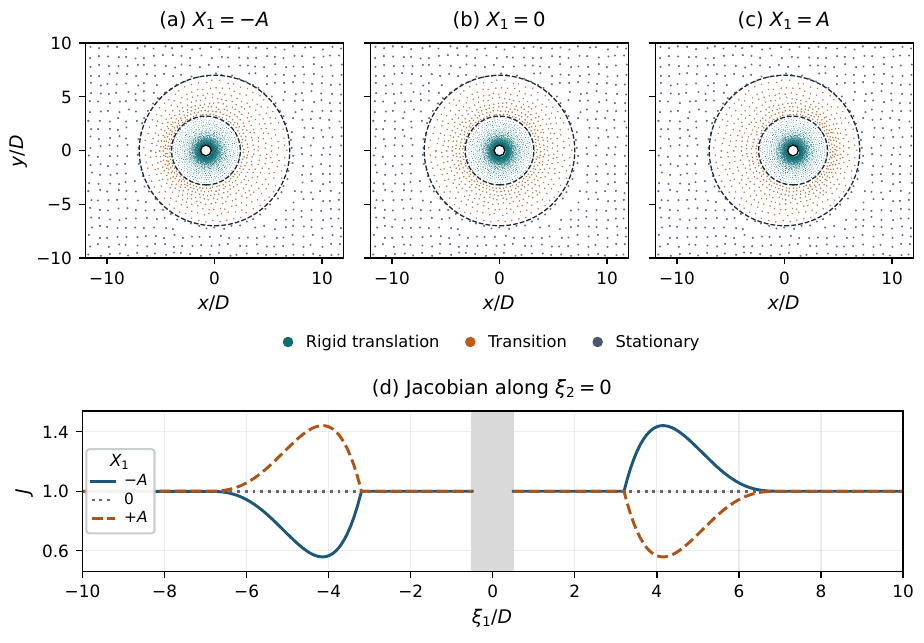}}
\caption{Motion of the 2733 centres under the ALE map (\ref{eq:map}). (\textit{a}--\textit{c}) The inner dashed circle translates with the cylinder and the outer dashed circle remains fixed. Colours identify regions by the reference radius $|\bm\xi|$. (\textit{d}) Jacobian on the horizontal diameter in reference coordinates. The shaded interval lies inside the cylinder. Compression and expansion exchange sides between the two extremes of the motion.}
\label{fig:ale_motion}
\end{figure}

We discretise the no-slip tank $[-12D,12D]\times[-10D,10D]$ with 2733 graded centres and one free flux mode. The nominal spacing increases from $0.045D$ near the cylinder to $0.85D$ in the far field, with local perturbations of up to $0.20h_j$ and $\alpha_{\rm inf}=1.65$. We use the polynomial wall factor in (\ref{eq:wall_factor}) with scales $0.90D$ at the cylinder and $1.80D$ at the tank walls. The flux, boundary-extension and force-test rings all have width $1.10D$. Their outer radius $1.60D$ lies inside the rigidly translating region of radius $r_a=3.2D$ (Fig.~\ref{fig:ale_motion}). Beyond $r_b=7D$ the centres and quadrature points remain fixed. Since $\max_{0\le s\le1}|P'(s)|=135/64$, (\ref{eq:jac}) gives
\begin{equation}\label{eq:osc_jac_bound}
 J\ge 1-\frac{135}{64}\frac{A}{r_b-r_a}>0.55
\end{equation}
throughout the cycle. The map therefore preserves orientation even at maximum displacement.

Of the 34\,368 quadrature points, 20\,524 have time-independent basis samples. At the remaining 13\,844 points we tabulate the two velocity matrices $E_\mu$ and the three independent gradient matrices in (\ref{eq:ale_evaluation}) at 41 equally spaced cylinder positions in $[-A,A]$. We use a common sparsity pattern and cubic Hermite interpolation with finite-difference slopes. Differentiating the interpolant with respect to $X_1$ and multiplying by $U_1$ gives $\dot E_\mu$. We set $G_{22}=-G_{11}$ throughout. At $X_1=0.37123A$, the relative Frobenius difference between the five stacked interpolated matrices and their directly assembled counterparts is $4.36\times10^{-6}$. This check concerns one position. Direct evaluation of the basis at observation points is independent of the table.

For the Lanczos approximation (\ref{eq:lanczos_action}), we check the following stopping criterion every four iterations,
\begin{equation}\label{eq:lanczos_tolerance}
 \Delta t\,\beta_j
 \big|\bm e_j^\TT\varphi_{i+1}(-\Delta t \mathsf J_j)\bm e_1\big|
 \le 10^{-9},\qquad i=1,2 .
\end{equation}
Here $\beta_j$ is the next subdiagonal entry of the Lanczos recurrence for $L_*$, including viscosity. The larger of the two Krylov dimensions was 12 in 944 of the 945 steps and 16 in the remaining step.

\subsubsection{Vortex dynamics and velocity profiles}

Reflection about $y=0$ leaves $u$ even and $v$ odd for a symmetric flow. The extension in (\ref{eq:bodyext}) has the same symmetry, so $\psihom$ is odd in $y$ when its outer boundary value is zero. Its constant value on the cylinder must then vanish. We leave this coefficient free and obtain $\max_t|c_{\eta,1}|/(U_{\max}D)=8.17\times10^{-5}$. This checks the symmetry of the flux relative to the extension. The maximum no-slip error sampled at 256 cylinder surface points at seven phases of the fifth cycle is $1.52\times10^{-15}U_{\max}$.

\begin{figure}[!t]
\centerline{\includegraphics[width=\plotspan]{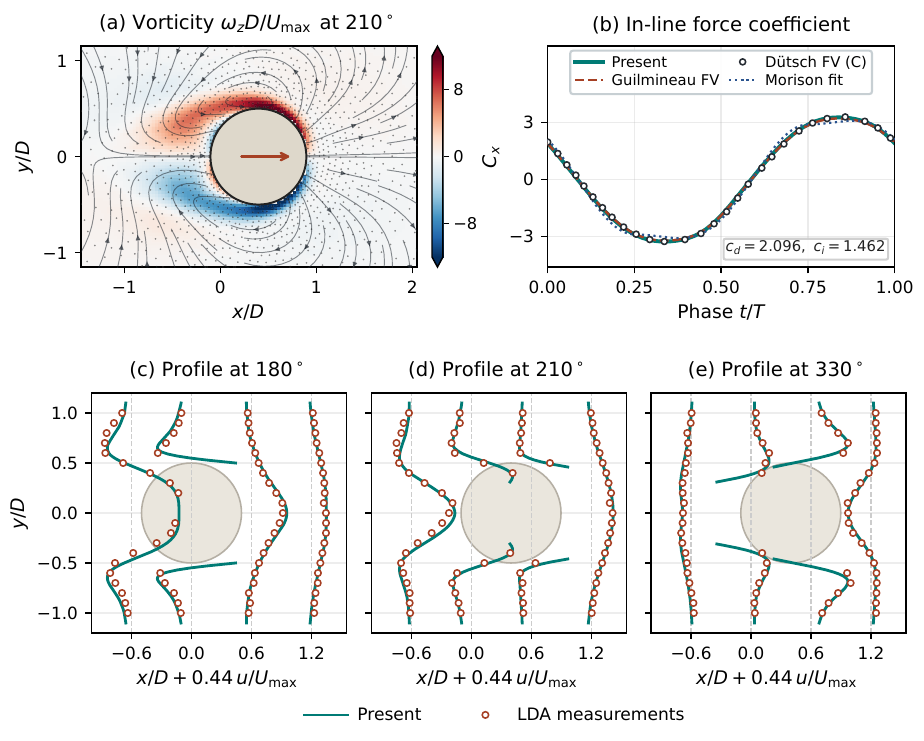}}
\caption{Oscillating cylinder at $\ReNum=100$ and $\KCNum=5$. (\textit{a}) Vorticity, instantaneous laboratory-frame streamlines and centres at $210^\circ$. The arrow indicates the cylinder velocity. (\textit{b}) Fifth-cycle in-line force, its Morison reconstruction and finite-volume (FV) results from \citet{dutsch1998low} (set C) and \citet{guilmineau2002numerical}. (\textit{c}--\textit{e}) Horizontal velocity at $180^\circ$, $210^\circ$ and $330^\circ$ compared with the laser-Doppler anemometry (LDA) measurements of \citet{dutsch1998low}. At each station $x_s$, horizontal displacement from the dashed line $x_s/D$ represents $0.44\,u/U_{\max}$.}
\label{fig:jfm_moving}
\end{figure}

At $180^\circ$ the cylinder crosses the tank centre at its maximum rightward speed. At $210^\circ$ it is still moving right but decelerating. Layers of positive vorticity above the cylinder and negative vorticity below it extend into the wake on the left, forming a counter-rotating pair (Fig.~\ref{fig:jfm_moving}\textit{a}). The cylinder reverses at $270^\circ$. At $330^\circ$ it passes through the same position as at $210^\circ$, now moving left. Comparing these phases at fixed laboratory stations separates the change in flow from a shift in cylinder position.

Figure~\ref{fig:jfm_moving}\textit{c}--\textit{e} shows $u$ at $x_s/D=-0.6,0,0.6,1.2$. At $(x/D,y/D)=(-0.6,0)$ the computed $u/U_{\max}$ changes from $0.993$ at $210^\circ$ to $-0.190$ at $330^\circ$. The corresponding measured values are $0.857$ and $-0.182$. The calculation captures the sign change but overpredicts the rightward velocity at the earlier phase.

For a quantitative comparison we pool the 205 horizontal and 204 vertical velocity values digitised from the phase-averaged LDA profiles. Denoting the measured component at sample $j$ by $b_j^{\rm LDA}$ and its numerical counterpart by $b_{h,j}$, we define
\begin{equation}\label{eq:lda_rms}
 E_{\rm LDA}=\frac{1}{U_{\max}}
 \left[\frac{1}{N_s}\sum_{j=1}^{N_s}
 (b_{h,j}-b_j^{\rm LDA})^2\right]^{1/2}.
\end{equation}
The errors at $180^\circ$, $210^\circ$ and $330^\circ$ are $7.80\%$, $6.53\%$ and $4.95\%$, respectively. Pooling all $N_s=409$ samples gives $E_{\rm LDA}=6.56\%$.

\subsubsection{Hydrodynamic forces and Morison coefficients}

We normalise the force per unit span exerted by the fluid on the cylinder as
\begin{equation}\label{eq:osc_force}
 (C_x,C_y)=\frac{2(F_x,F_y)}{\rho U_{\max}^2D}.
\end{equation}
The maximum difference in $C_x$ between corresponding phases of cycles four and five is $0.281\%$ of the fifth-cycle peak magnitude, $3.264$. In the fifth cycle, $\max_\theta|C_x(\theta+\pi)+C_x(\theta)|$ is $0.182\%$ of the same peak, consistent with reversal of the in-line force after half a period. The transverse force remains small, with $\max_t|C_y|=7.79\times10^{-4}$.

Both force histories used for comparison in Fig.~\ref{fig:jfm_moving}\textit{b} are numerical. Set C of \citet{dutsch1998low} uses 98\,304 control volumes and 720 steps per period. Interpolating our fifth-cycle force to the 201 digitised samples of the $480\times400$ finite-volume solution of \citet{guilmineau2002numerical} gives a relative $\ell^2$ difference of $1.59\%$.

To interpret the phase dependence of the force, we follow \citet{dutsch1998low} and express the Morison approximation in terms of the cylinder velocity and acceleration,
\begin{equation}\label{eq:morison_dimensional}
 F_x^{\rm M}=-\tfrac12\rho D c_d U_1|U_1|
             -\tfrac14\rho\pi D^2c_i\dot U_1 .
\end{equation}
Substitution of (\ref{eq:osc_motion}) and normalisation by (\ref{eq:osc_force}) give
\begin{equation}\label{eq:morison_model}
 C_x^{\rm M}=c_d\cos\theta\,|\cos\theta|
       -(\pi^2/\KCNum)c_i\sin\theta .
\end{equation}
The drag term has zero projection onto $\sin\theta$ and the inertia term has zero projection onto $\cos\theta$. Since $\int_0^{2\pi}|\cos\theta|^3\,\dd\theta=8/3$, matching the first harmonic gives
\begin{equation}\label{eq:morison}
\begin{aligned}
 c_d&=\frac38\int_0^{2\pi}C_x(\theta)\cos\theta\,\dd\theta,\\
 c_i&=-\frac{\KCNum}{\pi^3}\int_0^{2\pi}C_x(\theta)\sin\theta\,\dd\theta .
\end{aligned}
\end{equation}
From 180 equally spaced samples in the fifth cycle we obtain $(c_d,c_i)=(2.096,1.462)$, compared with $(2.09,1.45)$ for set C of \citet{dutsch1998low} and $(2.080,1.434)$ from \citet{guilmineau2002numerical}.

At $210^\circ$ and $330^\circ$ the cylinder has the same acceleration but opposite velocities. The model inertia contribution is $+1.443$ at both phases, while the drag contribution changes from $-1.572$ to $+1.572$. The two terms nearly cancel at $210^\circ$ and reinforce each other at $330^\circ$, explaining the contrast between the computed $C_x=-0.060$ and $3.014$. Over the full cycle the relative $\ell^2$ difference between the reconstruction and the computed force is $7.53\%$. This difference measures the part of the waveform left unresolved by the two fitted coefficients.

\FloatBarrier
\section{Gap-flow redistribution and wake dynamics in confined cylinder flow}
\label{sec:unsteady}

The two-cylinder cavity in Section~\ref{subsec:twincyl} illustrates how the choice of flux modes affects the steady circulation. We now ask how a time-dependent partition of a fixed inflow between two gaps affects the wake of a confined cylinder. We first validate the free wake at $\ReNum=100$. We then impose two different constraints on the lower-gap flux and examine the response of the forces and the wake. Finally, we repeat the comparison at the natural mean flux for $\ReNum=1000$.

\subsection{Vortex shedding past a confined cylinder}
\label{subsec:dfg}

\subsubsection{Channel geometry and flux representation}

A cylinder of diameter $D=0.10\,\mathrm{m}$ is fixed at $(X_1,Y_1)=(0.20,0.20)\,\mathrm{m}$ in the $2.2\,\mathrm{m}$ long channel of the DFG 2D-2 benchmark \citep{schafer1996benchmark}. The channel height is $H=0.41\,\mathrm{m}$, so the cylinder lies slightly below the centreline. The lower and upper gaps have widths $0.15$ and $0.16\,\mathrm{m}$, respectively. With mean inlet speed $\bar U=1\,\mathrm{m\,s^{-1}}$ and $\nu=10^{-3}\,\mathrm{m^2\,s^{-1}}$, we have $\ReNum=\bar U D/\nu=100$. We define $(C_D,C_L)=2(F_x,F_y)/(\rho\bar U^2D)$.

The inlet profile $u_P(y)=6\bar U(y/H)(1-y/H)$ has primitive $\psi_P$. For this geometry, (\ref{eq:trial_space}) becomes
\begin{equation}\label{eq:inlet}
\begin{aligned}
 \psi_P(y)&=\bar U(3y^2/H-2y^3/H^2),\\
 \psi_h(\bm x,t)&=\underbrace{(1-\eta_1^{\rm ext}(\bm x))\psi_P(y)}_{\psi_{\rm ext}(\bm x)}
 +\sum_{j=1}^{N_{\rm cent}}c_j(t)B(\bm x)\widetilde N_j(\bm x)+c_\eta(t)\eta_1(\bm x).
\end{aligned}
\end{equation}
The extension and flux rings both have width $0.115\,\mathrm{m}$. The extension and its gradient vanish at the cylinder, leaving the boundary value of $\psi_h$ there equal to $c_\eta=c_{\eta,1}$. On the lower and upper walls $\psi_h$ is zero and $\bar U H$, respectively. Orienting both cuts upwards gives positive flux downstream. By (\ref{eq:cut}),
\begin{equation}\label{eq:gap}
 Q_{\rm bot}=c_\eta,\qquad
 Q_{\rm top}=Q_{\rm in}-c_\eta,\qquad
 Q_{\rm in}=\bar U H=0.410\,\mathrm{m^2\,s^{-1}} .
\end{equation}
The inlet thus fixes the sum of the gap fluxes while the momentum equations determine their partition.

\begin{figure}[!t]
\centerline{\includegraphics[width=\plotspan]{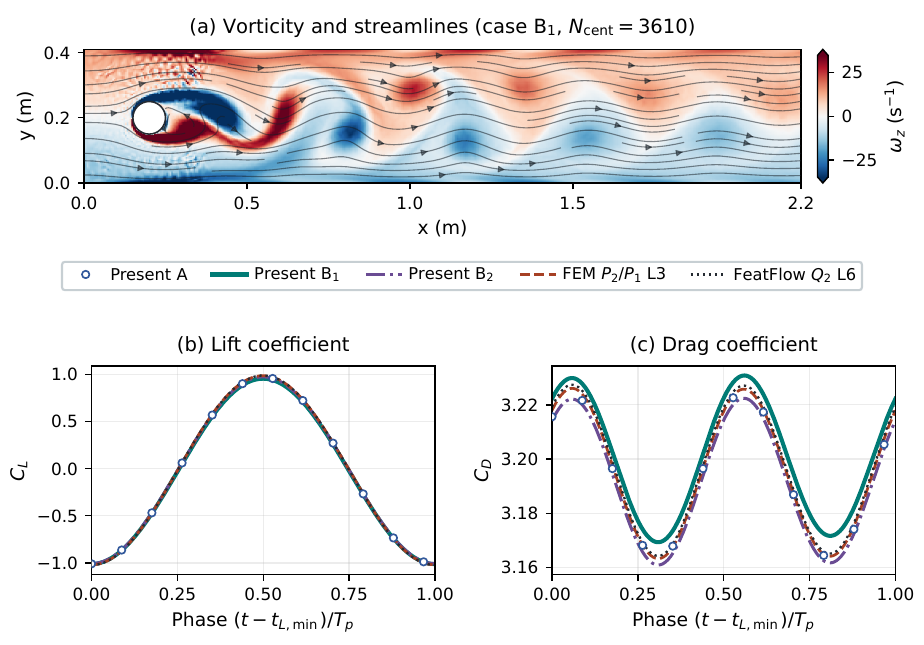}}
\caption{Confined cylinder wake at $\ReNum=100$. (\textit{a}) Instantaneous vorticity and streamlines for B$_1$. (\textit{b},\textit{c}) Lift and drag coefficients for A, B$_1$ and B$_2$ (Table~\ref{tab:dfg}) compared with curved $P_2/P_1$ finite elements (L3) and FeatFlow (L6) \citep{featflow2014archive}. Each shedding cycle of period $T_p$ starts at minimum lift.}
\label{fig:jfm_dfg}
\end{figure}

For the wall factor we use the hyperbolic tangent with scales $0.05$ at the inlet and channel walls and $0.03$ at the cylinder. We use order-five Gauss quadrature in the domain and order eight at the outlet. In evaluating the extension term in (\ref{eq:ode}) we remove the analytically vanishing contribution of $\bm u_P=(u_P,0)^\TT$ to the weak viscous load. Indeed, $\partial_n\bm u_P=0$ at the outlet, the tests vanish on $\Gamma_D$, and $u_P''$ is constant. Integration by parts therefore reduces this load to a multiple of $\int_\Omega\bm e_x\cdot\bm\varphi_i\,\dd\bm x$. This integral is zero since $\bm e_x=\nabla x$, the tests are solenoidal and $x$ is constant on the only boundary where their normal trace can be nonzero.

\subsubsection{Numerical accuracy and benchmark comparisons}

Cases A and B$_1$ use different perturbations of the same nominal point distribution ($3610$ centres, jitter up to $0.20h_j$). B$_2$ retains the centres of B$_1$ and increases $\alpha_{\rm inf}$ from $1.46$ to $1.85$. The additional flux mode gives 3611 unknowns in each case. For the paired calculations and stability analysis in Section~\ref{subsec:gapflow}, we also evaluate the free wake on a coarser cloud C with 2393 centres and $\alpha_{\rm inf}=1.46$.

For A, B$_1$ and B$_2$ we take $\Delta t=0.001\,\mathrm{s}$ and include the symmetric outlet term $B_0$ in the exponential. The Pad\'e degree is 7 for A and B$_1$ and 5 for B$_2$. We sample the absolute errors of both scalar $\varphi_i$ on $[-1.2\Delta t\,\lambda_{\max},0]$, where $\lambda_{\max}$ estimates the largest eigenvalue of $L_*$. The largest sampled error is $4.55\times10^{-9}$. This checks the matrix-function approximation separately from time discretisation. The free run on C uses $\Delta t=0.002\,\mathrm{s}$, degree 7 and explicit outlet treatment.

The two shear layers shed vortices alternately (Fig.~\ref{fig:jfm_dfg}\textit{a}). After half a shedding period $T_p$, their approximate interchange reverses the transverse force while leaving the streamwise force nearly unchanged. Consequently, drag peaks twice per lift cycle (Fig.~\ref{fig:jfm_dfg}\textit{b},\textit{c}). The slight offset of the cylinder breaks exact reflection symmetry. We align each cycle at minimum lift to compare waveforms and assess frequency separately through $\StNum=D/(\bar U T_p)$.

All four Strouhal numbers lie in the benchmark interval (Table~\ref{tab:dfg}). Peak drag lies within the interval for A, B$_1$ and B$_2$ and slightly below it for C. All four runs underpredict peak lift by $1.5$--$3.4\%$ relative to the FeatFlow value $0.9866$, itself just below the 1996 range. On identical centres the relative velocity error decreases from $1.389\%$ for B$_1$ to $0.488\%$ for B$_2$. The error on C is smaller than on A and B$_1$. These comparisons assess sensitivity to point placement and support size across the chosen configurations, without establishing a spatial convergence rate.

\begin{table}[!t]
\caption{Free wake at $\ReNum=100$. The relative velocity errors against the curved $P_2/P_1$ solution L4 over 48 phases are $1.119\%$, $1.389\%$, $0.488\%$ and $0.625\%$ for A, B$_1$, B$_2$ and C, respectively. Figure~\ref{fig:jfm_dfg} uses L3 for the time histories. The last row gives the intervals from \citet[table~4]{schafer1996benchmark}.}
\label{tab:dfg}
\centering
\footnotesize
\setlength{\tabcolsep}{2.5pt}
\begin{tabular*}{\textwidth}{@{\extracolsep{\fill}}lrrrrrr@{}}
\toprule
Case & Unknowns & $\StNum$ & $\overline{C}_D$ & $C_{D,\max}$ & $C_{L,\max}$ & $C_{L,\min}$ \\
\midrule
Free A & $3611$ & $0.30263$ & $3.1938$ & $3.2249$ & $0.9697$ & $-1.0088$ \\
Free B$_1$ & $3611$ & $0.30302$ & $3.2004$ & $3.2308$ & $0.9527$ & $-1.0111$ \\
Free B$_2$ & $3611$ & $0.30233$ & $3.1917$ & $3.2224$ & $0.9720$ & $-1.0065$ \\
Free C & $2394$ & $0.30226$ & $3.1799$ & $3.2111$ & $0.9689$ & $-0.9971$ \\
\midrule
Curved $P_2/P_1$ L4 & $106{,}212$ & $0.30176$ & $3.1961$ & $3.2276$ & $0.9873$ & $-1.0220$ \\
FeatFlow $Q_2$ L6 & --- & $0.30184$ & $3.1959$ & $3.2274$ & $0.9866$ & $-1.0213$ \\
DFG 2D-2 (1996) & --- & $0.295$--$0.305$ & --- & $3.22$--$3.24$ & $0.99$--$1.01$ & --- \\
\bottomrule
\end{tabular*}
\end{table}

\subsection{Influence of gap-flow constraints on wake dynamics}
\label{subsec:gapflow}

\begin{figure}[!t]
\centerline{\includegraphics[width=\plotspan]{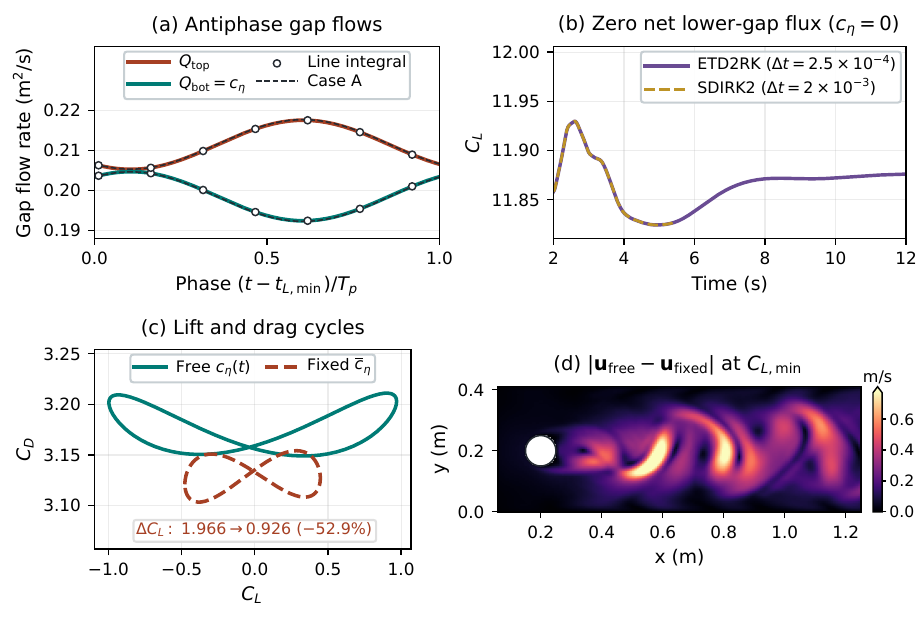}}
\caption{Gap-flow control at $\ReNum=100$. (\textit{a}) Free fluxes for B$_1$ (solid) and A (dashed), with line integrals for B$_1$ (circles). On cloud C, (\textit{b}) lift at zero net lower-gap flux, (\textit{c}) force cycles with free flux and with flux fixed at its mean and (\textit{d}) velocity difference at the respective lift minima.}
\label{fig:jfm_surgery}
\end{figure}

\subsubsection{Natural oscillations of the gap fluxes}

In experiments on a circular cylinder near a plane wall, \citet{he2017vortex} found that the gap-to-diameter ratio strongly affected wake asymmetry and shedding frequency. Here we keep both gap widths and the total inflow fixed. On cloud C the mean lower-gap flux is $0.19841\,\mathrm{m^2\,s^{-1}}$, or $48.4\%$ of the inflow. The wider upper gap carries the remaining $51.6\%$. The instantaneous lower-gap flux varies between $0.1923$ and $0.2046\,\mathrm{m^2\,s^{-1}}$, a half-range of only $1.5\%$ of the inflow.

The two fluxes oscillate in antiphase by (\ref{eq:gap}). The agreement between direct line integration and the ring coefficient in Fig.~\ref{fig:jfm_surgery}\textit{a} checks this representation. The phase of the flux relative to lift depends on the dynamics. We sample each of the last six complete cycles at 512 equally spaced phases starting at minimum lift. With the negative exponential convention for Fourier coefficients, the phase lead is $\arg(\widehat Q_{\rm bot,1}/\widehat C_{L,1})$. The fundamental of the lower-gap flux leads that of lift by approximately $142^\circ$ on all four clouds. To assess the response of the wake to a change in the flow partition, we next prescribe $Q_{\rm bot}$.

\subsubsection{Prescribed flux and constraint reaction}
Let $\bm c=(\bm c_a^\TT,c_\eta)^\TT$ collect the local coefficients $\bm c_a$ and the ring coefficient $c_\eta=Q_{\rm bot}$. Set $\bm R(\bm c)=\bm r(\bm c)-\nu K\bm c$ for this stationary geometry. With local indices denoted by $a$, the free system reads
\begin{equation}\label{eq:block}
 \begin{pmatrix}M_{aa}&M_{a\eta}\\ M_{\eta a}&M_{\eta\eta}\end{pmatrix}
 \begin{pmatrix}\dot{\bm c}_a\\ \dot c_\eta\end{pmatrix}
 =\begin{pmatrix}\bm R_a\\ R_\eta\end{pmatrix}.
\end{equation}
Prescribing a constant $c_\eta=Q_0$ eliminates one unknown and one equation. The remaining equations are
\begin{equation}\label{eq:fixed}
\begin{aligned}
 M_{aa}\dot{\bm c}_a
 &=\bm r_a(\bm c_a,Q_0)-\nu K_{aa}\bm c_a\\
 &\quad-\nu K_{a\eta}Q_0 .
\end{aligned}
\end{equation}
A prescribed time-dependent flux $Q_0(t)$ would also contribute $-M_{a\eta}\dot Q_0$ on the right-hand side. For either prescription, no extra integral equation or multiplier is needed in the time step. The ring still contributes to the viscous load and to the velocity used in the nonlinear terms. Consequently a change in $Q_0$ requires a new time integration even when the local matrices are unchanged.

For constant $Q_0$, the omitted row gives the generalised reaction in the unit-flux basis,
\begin{equation}\label{eq:reaction}
 \mathcal R_\eta=M_{\eta a}\dot{\bm c}_a-R_\eta(\bm c_a,Q_0).
\end{equation}
For a free, time-dependent flux, the corresponding residual includes $M_{\eta\eta}\dot c_\eta$ and vanishes by (\ref{eq:block}). In the constrained system, multiplying the full residual by $\bm c^\TT$ gives $Q_0\mathcal R_\eta$ as the reaction power in the energy balance for $\uhom$. In particular, zero flux can coexist with a nonzero reaction.

\subsubsection{Zero lower-gap flux and wake stability}
\label{subsec:zero_gap}

On cloud C we first set $c_\eta=0$. For the extension in (\ref{eq:inlet}) this is precisely the restriction that would result from omitting the flux mode. Local recirculation remains possible in the lower gap, but the entire net inflow must pass through the upper gap. Its cross-sectional mean speed increases from $1.32$ to $2.56\,\mathrm{m\,s^{-1}}$. Thus this constraint changes both the mean partition and the admissible fluctuations.

We initialise the calculation with five times the zero-flux steady velocity at $\ReNum=20$ and include $B_0$ in the exponential. A second-order singly diagonally implicit Runge--Kutta (SDIRK2) calculation starting from the ETD2RK state at $t=1.5\,\mathrm{s}$ reproduces the transient over the common observation interval (Fig.~\ref{fig:jfm_surgery}\textit{b}). The lift fluctuations decay, but the steady lift coefficient is large, $C_L\simeq11.88$ (Table~\ref{tab:flux_response}). The large transverse load and negative streamwise force are obtained with the rigid-translation tests (\ref{eq:force_tests}) in the presence of the constraint reaction. They characterise this strongly asymmetric constrained flow and are excluded from the benchmark comparison.

\begin{table}[!b]
\caption{Response to the lower-gap flux constraint on cloud C at $\ReNum=100$. The free and fixed-mean rows report periodic forces and their peak-to-peak ranges. The zero-flux row gives the steady lift and has no shedding period. The last column gives the largest growth rate at the corresponding discrete equilibrium where computed.}
\label{tab:flux_response}
\centering
\footnotesize
\setlength{\tabcolsep}{2pt}
\begin{tabular*}{\textwidth}{@{\extracolsep{\fill}}lrrrrrrr@{}}
\toprule
Flux condition & $\overline Q_{\rm bot}$ ($\mathrm{m^2\,s^{-1}}$) & $\overline C_L$ & $\Delta C_L$ & $\overline C_D$ & $\Delta C_D$ & $\StNum$ & Growth rate ($\mathrm{s^{-1}}$)\\
\midrule
Free & 0.19841 & $-0.0146$ & 1.9660 & 3.1799 & 0.0621 & 0.30226 & $+2.5835$\\
Zero & 0 & 11.8776 & 0 & $-0.7024$ & 0 & --- & $-0.5242$\\
Fixed mean & 0.19841 & $-0.0157$ & 0.9261 & 3.1291 & 0.0508 & 0.31131 & ---\\
\bottomrule
\end{tabular*}
\end{table}

To distinguish decay of the transient from stability of the underlying equilibrium, we compute the free and constrained steady solutions separately by Newton iteration. For the free wake, a six-cycle average supplies the initial guess. With a steady solution $\bm c_s$ and perturbations proportional to $e^{\lambda t}$, the free eigenproblem is
\begin{equation}\label{eq:stability_eigenproblem}
 D_{\bm c}\bm R(\bm c_s)\bm h=\lambda M\bm h .
\end{equation}
The free equilibrium has an unstable pair $\lambda=(2.5835\pm2\pi\mathrm{i}(2.7650))\,\mathrm{s}^{-1}$. At zero flux, admissible perturbations have $\delta c_\eta=0$, so we use $D_{\bm c_a}\bm R_a(\bm c_{a,s},0)$ and $M_{aa}$. The largest real part is $-0.5242\,\mathrm{s}^{-1}$, consistent with the observed decay. Both the base flow and the perturbation space change. The eigenvalues establish local stability properties of these two discrete equilibria only.

\subsubsection{Fixed mean flux and fluctuating forces}

To retain the natural mean partition while suppressing its fluctuations, we set $c_\eta=Q_0=0.1984107\,\mathrm{m^2\,s^{-1}}$, the average over six free cycles. The local flow remains free to adjust, including its time average.
To initialise this test, we take the stored state $(\bm c_{a,f},Q_f)$ closest to the prescribed mean $Q_0$ in the last free cycle. Among states with $c_\eta=Q_0$, we minimise the squared change of velocity, $\delta\bm c^\TT M\delta\bm c$, where $\delta\bm c=((\bm c_a-\bm c_{a,f})^\TT,Q_0-Q_f)^\TT$. Stationarity with respect to the local coefficients gives
\begin{equation}\label{eq:projection}
 \bm c_{a,0}=\bm c_{a,f}+M_{aa}^{-1}M_{a\eta}(Q_f-Q_0).
\end{equation}
The minimum squared change is $(Q_f-Q_0)^2(M_{\eta\eta}-M_{\eta a}M_{aa}^{-1}M_{a\eta})$. The scalar in parentheses is the Schur complement of the unscaled mass matrix. This one-time initialisation minimises the disturbance from imposing the flux constraint. Subsequent steps integrate (\ref{eq:fixed}) without projecting the velocity.

The free and fixed-mean runs on C both use $\Delta t=0.002$ and explicit outlet treatment. Equation~(\ref{eq:reaction}) gives the constraint reaction (last-cycle r.m.s. $0.223$ in the unit-flux basis). Adding a multiple of $\gradperp\eta_1$ to a force test preserves its wall velocity but changes the virtual work of this reaction. We therefore evaluate both forces with identical rigid-translation tests (Section~\ref{subsec:force}).

Periodic shedding persists at fixed mean flux (Fig.~\ref{fig:jfm_surgery}\textit{c}). The lift range $\Delta C_L=C_{L,\max}-C_{L,\min}$ falls from $1.9660$ to $0.9261$ ($52.9\%$) and the drag range falls by $18\%$, whereas $\StNum$ rises by only $3\%$ (Table~\ref{tab:flux_response}). The mean drag coefficient decreases by $1.6\%$, and the mean lift changes by only $0.0011$. The largest relative change among these force measures is in the lift range.

To compare the velocity fields independently of the force diagnostic, we align the last complete cycles at their respective lift minima. Let $\bm u_{h,j}^{\rm f}$ and $\bm u_{h,j}^{\rm c}$ denote the total discrete velocities in the free and constrained runs at phase $j/64$, using the period of each wake. Cubic spline interpolation of the stored coefficients gives
\begin{equation}\label{eq:phasemetric}
 \left(\frac{\sum_{j=0}^{63}\|\bm u_{h,j}^{\rm f}-\bm u_{h,j}^{\rm c}\|_{L^2}^2}
 {\sum_{j=0}^{63}\|\bm u_{h,j}^{\rm f}\|_{L^2}^2}\right)^{1/2}
 =19.5\%.
\end{equation}
This comparison removes the phase drift caused by the period difference. At minimum lift the differences extend from the cylinder shoulders into the developing wake (Fig.~\ref{fig:jfm_surgery}\textit{d}).

\subsection{Response to a fixed mean gap flux at higher Reynolds number}
\label{subsec:high_re}

Does fixing the mean partition still reduce lift fluctuations while allowing vortex shedding at higher $\ReNum$? We retain the two-dimensional geometry and inlet profile of Section~\ref{subsec:dfg} and reduce $\nu$ to $10^{-4}\,\mathrm{m^2\,s^{-1}}$, giving $\ReNum=1000$. At each resolution we use the same centres and time step for the free and constrained runs, with $\alpha_{\rm inf}=1.46$, the quadrature rules of Section~\ref{subsec:dfg} and $B_0$ in the exponential. The clouds at different resolutions are non-nested. We use Pad\'e degree 4 except for the 2393-centre pair at $\Delta t=0.25\,\mathrm{ms}$, which uses degree 3.

Each free run starts from a Stokes solution. We set $Q_0$ to its mean lower-gap flux over $2\le t<6\,\mathrm{s}$ and apply (\ref{eq:projection}) to the stored state closest to $Q_0$ in the last $0.5\,\mathrm{s}$ of this interval. We restart the clock for the constrained run and sample the same time interval. Since the amplitudes vary between cycles, we compare root-mean-square fluctuations about each run's own time mean. With $b'=b-\overline b$, we define
\begin{equation}\label{eq:wake_rms}
 \sigma_L=\sqrt{\overline{(C_L')^2}},\qquad
 V_w=\left(\frac{1}{|\Omega_w|}\int_{\Omega_w}\overline{(v')^2}\,\dd\bm x\right)^{1/2}.
\end{equation}
The near-wake region $\Omega_w$ spans $D\le x-X_1\le4D$ and $|y-Y_1|\le D$. We sample forces and fluxes every $0.002\,\mathrm{s}$ and velocity fields every $0.01\,\mathrm{s}$. We estimate $\StNum$ from the dominant frequency of the Hann-windowed lift fluctuations and evaluate the phase lead of the lower-gap flux at that frequency.

\begin{table}[!b]
\caption{Free and fixed-mean pairs at $\ReNum=1000$. Subscripts f and c denote the free and constrained runs. The prescribed $Q_0$ is the free-run average for each row. The phase lead $\phi$ refers to the free run. The last two columns give $100(b_{\rm c}/b_{\rm f}-1)$ for the two measures in (\ref{eq:wake_rms}).}
\label{tab:high_re}
\centering
\footnotesize
\setlength{\tabcolsep}{1.5pt}
\begin{tabular*}{\textwidth}{@{\extracolsep{\fill}}rrrrrrrrrr@{}}
\toprule
$N_{\rm cent}$ & $\Delta t$ & $Q_0$ & $\phi$ & $\sigma_{L,\rm f}$ & $\sigma_{L,\rm c}$ & $\StNum_{\rm f}$ & $\StNum_{\rm c}$ & Change in $\sigma_L$ & Change in $V_w$\\
 & (ms) & ($\mathrm{m^2\,s^{-1}}$) & (deg.) & & & & & (\%) & (\%)\\
\midrule
2393 & 0.50 & 0.19829 & 127.5 & 1.838 & 1.416 & 0.4161 & 0.4149 & $-23.0$ & $+0.9$\\
3610 & 0.50 & 0.20010 & 133.8 & 2.022 & 1.437 & 0.3860 & 0.4039 & $-28.9$ & $-0.9$\\
4791 & 0.50 & 0.19809 & 138.2 & 2.746 & 1.769 & 0.3594 & 0.3993 & $-35.6$ & $+0.3$\\
\midrule
2393 & 0.25 & 0.19881 & 128.3 & 1.836 & 1.496 & 0.4109 & 0.4280 & $-18.5$ & $+3.8$\\
4791 & 0.25 & 0.19782 & 137.8 & 2.709 & 1.560 & 0.3616 & 0.3748 & $-42.4$ & $-5.0$\\
7198 & 0.25 & 0.19779 & 139.5 & 2.689 & 1.526 & 0.3560 & 0.3747 & $-43.2$ & $-4.6$\\
9586 & 0.25 & 0.19924 & 139.0 & 2.503 & 1.468 & 0.3647 & 0.3720 & $-41.3$ & $-7.3$\\
\bottomrule
\end{tabular*}
\end{table}

\begin{figure}[!t]
\centerline{\includegraphics[width=\plotspan]{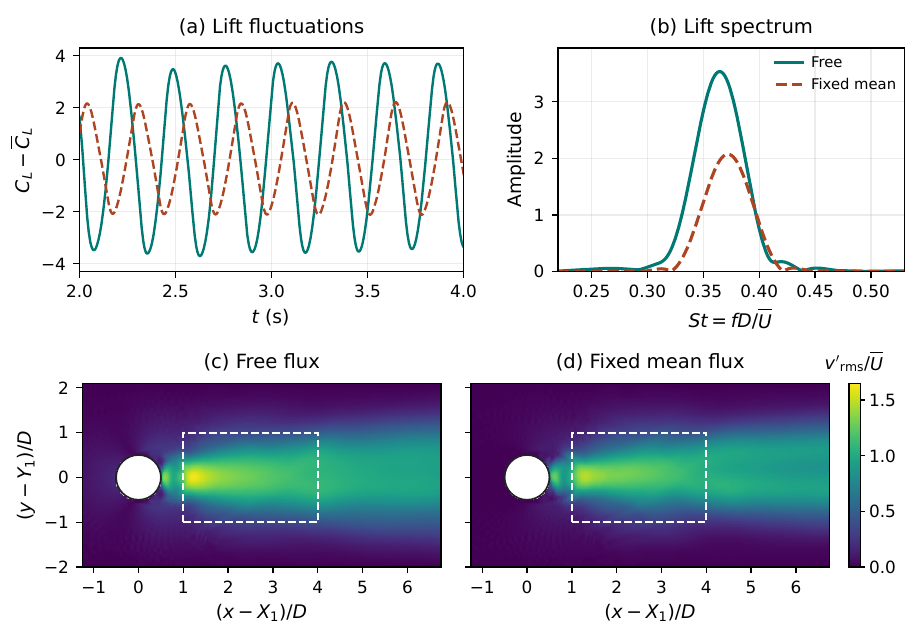}}
\caption{Confined cylinder at $\ReNum=1000$ with 9586 centres and $\Delta t=0.25\,\mathrm{ms}$. (\textit{a}) First two seconds of each four-second sample, with independent clocks and no phase alignment. (\textit{b}) Single-sided lift amplitude spectra over the full samples, normalised by the gain of the Hann window. (\textit{c},\textit{d}) Local transverse velocity fluctuations $v'_{\rm rms}=\sqrt{\overline{(v')^2}}$ on a common scale. Dashed boxes mark $\Omega_w$ in (\ref{eq:wake_rms}).}
\label{fig:high_re}
\end{figure}

On the finest cloud the mean lower-gap flux is $48.6\%$ of the inflow, close to $48.4\%$ at $\ReNum=100$. Its r.m.s. fluctuation reaches $3.11\%$ of the inflow, compared with $1.06\%$ at $\ReNum=100$. Despite this increase, the phase lead on the three finest clouds remains close to $139^\circ$ (Table~\ref{tab:high_re}), within about $4^\circ$ of the lower-Reynolds-number result.

Fixing the mean flux reduces $\sigma_L$ in all seven pairs. On the three finest clouds at $\Delta t=0.25\,\mathrm{ms}$, $\sigma_L$ falls by $41$--$43\%$, whereas $V_w$ falls by only $4.6$--$7.3\%$. Restricting the samples to complete cycles between successive lift maxima gives reductions of $42$--$43\%$ in $\sigma_L$ on the same clouds. On the finest cloud the mean drag coefficient falls from $3.315$ to $3.038$. The lift retains a distinct spectral peak in both runs (Fig.~\ref{fig:high_re}\textit{a},\textit{b}). The transverse velocity at $(X_1+2D,Y_1)$ peaks at the same respective frequencies to within $0.001$ in $\StNum$, confirming that shedding persists. The transverse fluctuations remain strong downstream even as the lift fluctuations decrease (Fig.~\ref{fig:high_re}\textit{c},\textit{d}).

The response also varies with distance from the cylinder. We evaluate the same transverse fluctuation measure over strips of width $D$ in the streamwise direction, retaining $|y-Y_1|\le D$. On the finest cloud the reduction is $10.6\%$ between $D$ and $2D$ downstream of the centre and $3.4\%$ between $5D$ and $6D$. The influence of the constraint on this measure is therefore more pronounced close to the cylinder.

For comparison, we repeated the free and fixed-mean runs on C at $\ReNum=100$ with the same outlet split as at $\ReNum=1000$ and the original $Q_0$. Using $6\le t<10\,\mathrm{s}$ for the free run and $2\le t<6\,\mathrm{s}$ after imposing the constraint, we obtain reductions of $53\%$ in $\sigma_L$ and $6\%$ in $V_w$. The reductions in the same two strips are $12.1\%$ and $3.2\%$, respectively. At both Reynolds numbers the transverse load is thus more sensitive to the constraint than the transverse motion averaged over the near wake.

The magnitude of the response remains sensitive to discretisation and sampling. For example, the free $\sigma_L$ changes by $6.9\%$ between the two finest clouds. A preliminary 2393-centre free run at $\Delta t=1\,\mathrm{ms}$ became unstable at $t=1.24\,\mathrm{s}$ and is excluded from the statistics. On 4791 centres, a separate check holds the projected initial state and $Q_0=0.1980893\,\mathrm{m^2\,s^{-1}}$ fixed. Halving $\Delta t$ from $0.50$ to $0.25\,\mathrm{ms}$ changes the constrained $\sigma_L$ from $1.769$ to $1.558$ and $\StNum$ from $0.3993$ to $0.3719$. On 9586 centres the free-run peak shifts from $0.3630$ to $0.3704$ between the two halves of the sample, comparable to the difference between the two full-window peaks. The data support a stronger response in lift amplitude than in shedding frequency, but do not resolve a precise frequency shift or a resolution-independent reduction in lift.

Separate zero-flux runs at $\ReNum=1000$ on 2393 and 4791 centres still exhibit appreciable fluctuations at $t=5\,\mathrm{s}$. These short records leave the stability of the zero-flux equilibrium at this Reynolds number open.

\FloatBarrier
\section{Conclusions}
\label{sec:conclusion}

We have developed a meshfree streamfunction formulation for two-dimensional incompressible flows in multiply connected domains with stationary and moving boundaries. Rotated gradients of reproducing streamfunctions give pointwise divergence-free velocities. A squared wall factor and an analytic extension enforce the prescribed boundary velocities exactly. The wall factor also makes every local streamfunction vanish on all solid boundaries. Adding one ring function per obstacle restores the freedom to vary all $k$ cut fluxes independently. A rank argument shows that this linear enrichment requires at least $k$ scalar modes.

The Galerkin momentum equations couple the local and flux coefficients. Exponential integration of Stokes diffusion advances both sets of coefficients without pressure projection. The ALE formulation accounts for changes in the basis functions and quadrature weights as the point cloud moves. Divergence-free virtual translations yield the hydrodynamic forces without explicit pressure recovery.

For the manufactured solution, we observe approximately third-order convergence in velocity and second-order convergence in its gradient as we refine the disordered point clouds and increase the quadrature order. On a fixed cloud, ETD2RK converges at second order in time. The twin-cylinder tests show that flux accuracy also depends on the spatial support of the rings. Widening them on unchanged clouds reduces the velocity error below $1\%$ and both upper-gap flux errors below $0.3\%$. The oscillating-cylinder benchmark demonstrates the treatment of moving boundaries without remeshing.

Each ring coefficient measures a cut flux relative to the boundary extension. We can therefore track the flux without integrating the velocity across the cut or prescribe it without adding an integral equation or a Lagrange multiplier. In the latter case, the omitted momentum equation gives the constraint reaction through its residual. For the confined cylinder, this formulation lets us compare free and prescribed flow partitions with the same geometry, inlet profile and local approximation space. At both Reynolds numbers, fixing the lower-gap flux at its natural mean reduces lift fluctuations while shedding persists.

At $\ReNum=1000$, the quantitative response remains sensitive to time step and sampling duration. The two-dimensional model also excludes spanwise variations in the wake. We will develop a three-dimensional meshfree algorithm for incompressible flows with complex and moving boundaries. This will allow us to assess how spanwise wake dynamics affect the predicted loads and whether the trends observed here persist under experimentally relevant conditions.

\section*{Funding}
This work is supported by the National Natural Science Foundation of China (Grant No.~12425208) and National Key R\&D Program of China (Grant No.~2022YFA1203200).

\section*{Declaration of competing interest}
The authors report no conflict of interest.

\section*{Data availability}
The solver source code and benchmark data supporting this study are available from the corresponding author upon reasonable request.

\FloatBarrier
\raggedright
\bibliographystyle{plainnat}
\bibliography{references}

\end{document}